\documentclass[11pt]{article}
\usepackage{authblk}

\usepackage[margin=1in]{geometry}
\usepackage[utf8]{inputenc}
\usepackage[T1]{fontenc}
\usepackage{lmodern}
\usepackage{microtype}

\usepackage{amsmath,amssymb,amsthm,mathtools}
\usepackage{thm-restate,needspace}
\usepackage{enumitem}
\usepackage{xcolor}
\usepackage{tikz}
\usepackage{float}
\usetikzlibrary{arrows.meta}

\usepackage[round]{natbib}

\theoremstyle{plain}
\newtheorem{theorem}{Theorem}

\newtheorem{corollary}[theorem]{Corollary}

\newtheoremstyle{boldlemma}
  {}{}{\itshape}{}{\bfseries}{.}{ }
  {\thmname{#1}\thmnumber{ #2}\thmnote{ (#3)}}
\theoremstyle{boldlemma}
\newtheorem{lemma}[theorem]{Lemma}
\newtheorem{definition}[theorem]{Definition}
\newtheorem{fact}{Fact}

\theoremstyle{definition}

\theoremstyle{remark}

\newcommand{\R}{\mathbb{R}}
\newcommand{\E}{\mathbb{E}}
\newcommand{\Prob}{\mathbb{P}}

\definecolor{UTokyoBlue}{HTML}{9F353A}

\colorlet{channelprimary}{black!92}
\colorlet{channelsecondary}{black!46}
\colorlet{channelaccent}{black!18}
\colorlet{channelink}{black}
\colorlet{channelaxis}{black!82}
\colorlet{channelgray}{black!48}
\colorlet{channelguide}{channelgray}
\colorlet{channelsecondarytext}{black}
\colorlet{channelsecondaryline}{black!70}
\colorlet{channelaccentline}{black}
\colorlet{riverscaleone}{black!3}
\colorlet{riverscaletwo}{black!16}
\colorlet{riverscalethree}{black!39}
\colorlet{riverscalefour}{black!73}
\colorlet{riverscalefive}{black!95}
\usepackage[colorlinks=true,
            linkcolor=UTokyoBlue,
            citecolor=UTokyoBlue,
            urlcolor=UTokyoBlue]{hyperref}
\AddToHook{env/figure/begin}{\selectcolormodel{gray}\hypersetup{linkcolor=black}}

\title{
Gradient Descent is Optimal \\
for Nonconvex Optimization when $d\geq 7$
}
\date{}

\hypersetup{
  pdftitle={Gradient Descent is Optimal for Nonconvex Optimization when d is at least 7}
}

\author[1]{Huanjian Zhou\thanks{zhou-huanjian185@g.ecc.u-tokyo.ac.jp}}
\author[2]{Chengchang Liu\thanks{liuchengchang@westlake.edu.cn}}
\author[1,3]{Taiji Suzuki}
\affil[1]{The University of Tokyo}
\affil[2]{Westlake University}
\affil[3]{RIKEN Center for Advanced Intelligence Project}

\begin{document}
\pagenumbering{roman}
\pagestyle{empty}
\maketitle
\thispagestyle{empty}
\begin{abstract}
We study the first-order query complexity of finding an $\varepsilon$-stationary
point of an unconstrained nonconvex function with
a $\beta$-H\"older continuous gradient.
For $\beta=1$ and $d=7$, we prove that any randomized algorithm requires
$\Omega(\varepsilon^{-2})$ queries in the worst case to succeed with
probability at least $1/2$ on every instance.
This shows that gradient descent is minimax optimal in every dimension
$d\ge 7$, even when each query returns both the function value and the gradient.
More generally, for every $\beta\in(0,1]$ and every $d\ge 7$, we establish
a randomized lower bound of
$\Omega\big(\varepsilon^{-\min\left\{{(d-1)}/{3},\,{(1+\beta)}/{\beta}\right\}}\big)$
first-order queries.
The gradient descent method matches our lower bound for $d\geq \lceil 4+3/\beta\rceil$ and is worse than the trapping algorithms for $ d<2+1/\beta$.
Therefore, the minimum dimension for gradient descent optimality is
$\Theta(1/\beta)$.

\end{abstract}


\pagenumbering{arabic}
\pagestyle{plain}
\section{Introduction}

Nonconvex minimization lies at the core of modern machine learning, statistics,
and scientific computing~\citep{bottou2018,nesterov2018}. Without additional
structure, finding a global minimizer is intractable in the black-box
oracle model~\citep{nemirovsky1983}. Given an unconstrained objective
$f:\R^d\to\R$ and $\varepsilon>0$, we therefore consider the following problem:
\begin{equation}\label{eq:stationarity}
  \text{Find } x\in\R^d \text{ such that } \|\nabla f(x)\|<\varepsilon.
\end{equation}
We call any such $x$ an $\varepsilon$-stationary point.
Each first-order query at $x$ returns $(f(x),\nabla f(x))$.
For objectives with Lipschitz continuous gradients, gradient descent
achieves the dimension-free query complexity
$\mathcal{O}(\varepsilon^{-2})$~\citep{nesterov2018}.

For deterministic algorithms that query only gradients, this rate is
optimal for every $d\ge 1$~\citep{chewi2023}.
Randomization, however, permits faster rates in low dimensions.
Randomized gradient-only algorithms need only $\mathcal{O}(\varepsilon^{-1})$
queries for $d=1$~\citep{chewi2023} and $\widetilde{\mathcal{O}}(\varepsilon^{-4/3})$
queries for $d=2$~\citep{zhou2026trapping}.
With access to function values, even deterministic algorithms can find
an $\varepsilon$-stationary point in $\mathcal{O}(\log(1/\varepsilon))$ queries
for $d=1$~\citep{chewi2023} and $\mathcal{O}(\varepsilon^{-1})$ queries
for $d=2$~\citep{hollender2025}.
In the other direction, previous $\Omega(\varepsilon^{-2})$ lower bounds
for randomized first-order algorithms require the dimension to grow with
$1/\varepsilon$~\citep{carmon2020,zhangli2023quantum,wu2026tradeoffs}.
These bounds leave open the following question:
\par\smallskip
{\centering\itshape
How many dimensions suffice for gradient descent\\[2pt]
to be optimal among randomized first-order algorithms?\par}
\vskip 0.3em

We show that \emph{seven dimensions suffice}.
More generally, our lower bound captures the interplay between dimension
and gradient smoothness. For $\beta\in(0,1]$, we assume that the
$\beta$-H\"older constant of $\nabla f$ and the initial gap $f(0)-\inf_{x\in\R^d} f(x)$
are both at most one. Corollary~\ref{cor:lower-bound-general-parameters}
allows arbitrary bounds $L$ and $\Delta$, respectively.
We require success with probability at least $1/2$ on every instance.
In query bounds as $\varepsilon\downarrow0$, implicit constants may
depend on $d$ and $\beta$. For our lower bound and the gradient descent
upper bound, they depend only on $\beta$.

\begin{theorem}[\textbf{Informal, see Theorem~\ref{thm:main}}]
\label{thm:informal}
For every $d\ge 7$, any randomized first-order optimizer for finding an
$\varepsilon$-stationary point requires
$\Omega\bigl(\varepsilon^{-\min\left\{\frac{d-1}{3},\,1+\frac{1}{\beta}\right\}}\bigr)$
queries over $\beta$-H\"older smooth objectives.
\end{theorem}

We highlight two implications of Theorem~\ref{thm:informal}.
\begin{enumerate}[leftmargin=*]
\item \textbf{Optimality of gradient descent from dimension~7 onward.}
For $\beta=1$, both exponents in Theorem~\ref{thm:informal} equal $2$ at $d=7$.
Thus, for every $d\ge 7$, gradient descent attains the minimax query
complexity $\Theta(\varepsilon^{-2})$ even among randomized algorithms
with access to both function values and gradients.
\citet[Section~5, Question~2]{bubeck2020} asked whether
$\mathcal{O}(\varepsilon^{-1})$ function evaluations suffice on $[0,1]^d$ for every
fixed $d$. Our lower bound rules out this rate on $\R^d$ for $d\ge 7$.

\item \textbf{Critical dimension and smoothness.}
For $\beta$-H\"older gradients, $\lceil 4+3/\beta\rceil$ dimensions suffice
for gradient descent to be optimal among randomized first-order algorithms.
In this regime, the geometric and smoothness exponents satisfy
$\frac{d-1}{3}\ge 1+\frac{1}{\beta}$, so Theorem~\ref{thm:informal} matches the
$\mathcal{O}(\varepsilon^{-(1+1/\beta)})$ upper bound for gradient
descent~\citep{yashtini2016,cartis2017}.
Conversely, when $d<2+1/\beta$, randomized algorithms can improve on
gradient descent by a polynomial factor using gradients alone.
This follows from \citet{chewi2023} and \citet{zhou2026} for $d=1$
and from randomized trapping~\citep[Theorem~4.1]{zhou2026trapping}
for $2\le d<2+1/\beta$.

\Needspace{9\baselineskip}
Let $d_1^\star(\beta)$ and $d_{0+1}^\star(\beta)$ denote the smallest
dimensions in which gradient descent is optimal among randomized algorithms
with access to gradients alone and to both function values and gradients,
respectively. Combining these results and noting that an algorithm can
ignore function values, we obtain
\[
  \left\lceil 2+\frac{1}{\beta}\right\rceil
  \le d_1^\star(\beta)\le d_{0+1}^\star(\beta)
  \le \left\lceil 4+\frac{3}{\beta}\right\rceil .
\]
Thus, for either oracle, the critical dimension is $\Theta(1/\beta)$
as $\beta\downarrow0$.
\end{enumerate}

\section{Related Work}
\label{sec:other-related-work}

\paragraph{Dimension dependence of randomized lower bounds.}
For Lipschitz continuous gradients, \citet{carmon2020} proved the
$\Omega(\varepsilon^{-2})$ lower bound for randomized algorithms in dimension
$\mathcal{O}(\varepsilon^{-4}\log(1/\varepsilon))$.
\citet{zhangli2023quantum} reduced the dimension to
$\mathcal{O}(\varepsilon^{-2}\log(1/\varepsilon))$.
Fixing the inner task size in the construction of \citet{wu2026tradeoffs}
gives the same lower bound in dimension $\mathcal{O}(\log(1/\varepsilon))$.\footnote{In
\citet[Theorem~3.2]{wu2026tradeoffs}, set $h=0$ and fix $M$.
The initial gap is $\mathcal{O}(n)$ by Lemma~10.1, and the Hessian norm is $\mathcal{O}(1)$
by (49) and Theorem~11.2. Rescaling with $n\asymp\varepsilon^{-2}$
gives the claim.}

\paragraph{Randomization and function values.}
For deterministic gradient-only algorithms, the one-dimensional lower
bound of $\Omega(\varepsilon^{-(1+1/\beta)})$ extends to every
dimension by taking $f(x)=g(x_1)$~\citep{chewi2023,zhou2026}.
Randomization improves on this rate by a polynomial factor in dimensions
one and two~\citep{chewi2023,zhou2026,zhou2026trapping}.
With access to function values, the deterministic and randomized query
complexities on $\R$ both drop to
$\Theta(\log(1/\varepsilon))$~\citep{chewi2023,zhou2026}.
On $\R^2$ with $\beta=1$, the deterministic algorithm of
\citet{hollender2025} uses only $\mathcal{O}(\varepsilon^{-1})$
function evaluations.
More generally, for fixed $d\ge2$ and $\beta\in(0,1]$ with $L=\Delta=1$,
the deterministic trapping algorithm of \citet{zhou2026trapping} solves
problem~\eqref{eq:stationarity} using $\mathcal{O}(\varepsilon^{-(d-1)})$
function evaluations.

\paragraph{H\"older smoothness and nonsmooth stationarity.}
Whenever $\|\nabla f(x)\|\ge\varepsilon$, a suitable gradient step decreases
$f$ by $\Omega(L^{-1/\beta}\varepsilon^{1+1/\beta})$~\citep{cartis2017}.
Universal methods use line search to attain the exponent $1+1/\beta$
without knowing $\beta$ or $L$~\citep{ghadimi2019,nesterov2025}.
This exponent diverges as $\beta\downarrow0$.
For nonsmooth Lipschitz functions, no finite query bound guarantees a
point with a Clarke subgradient of norm below
$\varepsilon$~\citep{zhang2020,kornowski2022small}.
Goldstein stationarity allows convex combinations of subgradients at
points within distance $\delta$ of the output.
Under this relaxation, randomized algorithms admit dimension-free
guarantees~\citep{zhang2020,davis2022,tian2022}, whereas deterministic
local algorithms can require exponentially many queries in $d$~\citep{kornowski2026,ding2026}.

\paragraph{Geometric lower bounds.}
On $[0,1]^2$, \citet{bubeck2020} extended the deterministic lower
bound of \citet{vavasis1993} for approximate constrained stationarity
to randomized algorithms using unpredictable
walks~\citep{benjamini1998,haggstrom1998}.
For unconstrained problems with $\beta=1$, the planar hard instances
of \citet[Theorem~3.2 and Remark~1]{hollender2025} extend to every
$d\ge2$ by making the objective independent of the remaining coordinates.
This gives first-order query lower bounds of $\Omega(\varepsilon^{-1})$
for deterministic algorithms and $\widetilde{\Omega}(\varepsilon^{-1})$
for randomized algorithms.

\section{Preliminaries}
\label{sec:preliminaries}

\paragraph{Notation.}
Let $\mathbb{N}_0 := \{0,1,2,\dots\}$ and $[n]:=\{1,\ldots,n\}$ for any positive integer $n$.
For $u\in\mathbb{R}$, let $u_+:=\max\{u,0\}$.
For any integer $d\ge 1$, we write $\|\cdot\|$ for the Euclidean norm on $\mathbb{R}^d$ and $B_d(x,r) := \{z\in\mathbb{R}^d : \|z-x\|\le r\}$ for the closed Euclidean ball of radius $r\ge 0$ centered at $x\in\mathbb{R}^d$.
For matrices, $\|\cdot\|$ denotes the operator norm induced by the Euclidean norm.
For $g(X)>0$, we write $f(X)=o(g(X))$ if $\frac{f(X)}{g(X)}\to 0$ as $X\to\infty$.

\paragraph{Function class and stationarity.}
Fix a dimension $d\ge 1$ and a H\"older exponent $\beta\in(0,1]$. For $f\in C^1(\mathbb R^d)$, write $f_\star := \inf_{x\in\mathbb R^d} f(x)$ and $[\nabla f]_\beta := \sup_{x\neq y}\frac{\|\nabla f(x)-\nabla f(y)\|}{\|x-y\|^\beta}$. Given $L,\Delta>0$, define
\[
\mathcal F_{d,\beta}(L,\Delta)
:= \bigl\{f\in C^1(\mathbb R^d) : [\nabla f]_\beta\le L,\ f_\star>-\infty,\ f(0)-f_\star\le\Delta\bigr\}.
\]
For $\varepsilon>0$, a point $x\in\mathbb R^d$ is $\varepsilon$-stationary if $\|\nabla f(x)\|<\varepsilon$.

\paragraph{Oracle model.}
At any query point $x\in\mathbb R^d$, the first-order oracle returns $\mathcal O_f(x)=(f(x),\nabla f(x))$.

\paragraph{Randomized algorithms and query complexity.}
A randomized algorithm receives parameters $d,\beta,L,\Delta,\varepsilon$ and an internal random seed independent of $f$. It chooses each query point as a function of the preceding oracle responses and its random seed, and returns an output $\widehat x\in\mathbb R^d$. Let $\mathcal C_{d,\beta}(\varepsilon,L,\Delta)$ denote the smallest $q\in\mathbb N_0$ for which there exists a randomized algorithm making at most $q$ queries to $\mathcal O_f$ on every run that, for every $f\in\mathcal F_{d,\beta}(L,\Delta)$, returns an $\varepsilon$-stationary point with probability at least $\frac{1}{2}$ over its random seed. If no such finite $q$ exists, we set $\mathcal C_{d,\beta}(\varepsilon,L,\Delta):=+\infty$.

Next, we observe that a simple rescaling reduces the general setting $(L,\Delta)$ to the normalized case $L=\Delta=1$.
The proof is deferred to Appendix~\ref{app:proof-normal}.

\begin{lemma}[Normalization]
\label{lmm:normal}
For every $L,\Delta,\varepsilon>0$, it holds that
\[
\mathcal C_{d,\beta}(\varepsilon,L,\Delta)
= \mathcal C_{d,\beta}\Bigl(\frac{\varepsilon}{L^{\frac{1}{1+\beta}}\Delta^{\frac{\beta}{1+\beta}}},1,1\Bigr).
\]
\end{lemma}

\section{The Hard Family}
\label{sec:riverbed-hard-family}

We construct a random function $g_S$ whose gradient can be small only
near the exit of a random channel. Section~\ref{sec:rb-global} defines
$g_S$ in terms of a center curve and a platform field, both constructed
recursively in Section~\ref{sec:rb-recursive}.
Section~\ref{sec:rb-basic-properties} establishes the localization,
regularity, and oracle locality properties used in Section~\ref{sec:lower-bound}.

\subsection{Hard Function}
\label{sec:rb-global}

\begingroup
\addtolength{\abovedisplayskip}{-4.5pt}
\addtolength{\belowdisplayskip}{-4.5pt}
Fix $d\ge7$ and $\beta\in(0,1]$, and let
$\alpha:=\min\left\{\frac{d-1}{3},\,1+\frac{1}{\beta}\right\}$
denote the exponent of $1/\varepsilon$ in Theorem~\ref{thm:informal}.
Write $x=(t,z)\in\R\times\R^{d-1}$, where $t$ denotes time.
For $X>0$, 
we use the smoothing scale $w(X):=X^{1-1/\alpha}$ to define
$C^2$ approximations to the positive part $u_+$ and the Euclidean norm
$\|z\|$, respectively, by
\begin{equation}\label{rb:cutoffs}
 p_X(u)=u\,s\left(\frac{u}{w(X)}\right)~~~\text{and}~~~
 d_X(z)=\sqrt{w(X)^2+\|z\|^2},
\end{equation}
where $s(u)=10u^3-15u^4+6u^5$ on $[0,1]$, extended by zero to the
left and one to the right. Thus $p_X(u)=u_+$ outside $(0,w(X))$.

Let $S\ge S_0$ denote the channel duration, where $S_0=S_0(d,\beta)>0$
is sufficiently large. Define the random function $g_S\colon\R^d\to\R$ by
\begin{equation}\label{rb:global}
 g_S(t,z)=
 \underbrace{B_S(t,z)}_{\text{public background}}
 -\underbrace{\Pi(t,z)}_{\text{platforms}}
 -\underbrace{A(t,z)\left(1-\frac{Z(t,z)}{A(t,z)}\right)_+^3}_{\text{channel well}}.
\end{equation}
All realizations share the public background $B_S\colon\R^d\to\R$,
a $C^2$ approximation to $|t|+\frac{\|z\|}{512}$ given by
\[
 B_S(t,z)=t+2p_S(-t)+\frac{d_S(z)}{512}.
\]
Section~\ref{sec:rb-recursive} constructs a center curve
$C\colon\R\to\R^{d-1}$ that determines the location of the channel
and a platform field $\Pi\colon\R^d\to[0,\infty)$ that controls its local depth.
We define the local depth $A\colon\R^d\to(0,\infty)$ by
\begin{equation}\label{rb:depth}
 \begin{aligned}
 A(t,z)&=\bigl(t-\Pi(t,z)\bigr)-(-S-t)+2p_S(-t)-2p_S(t-S)\\
       &=S+2t+2p_S(-t)-2p_S(t-S)-\Pi(t,z).
 \end{aligned}
\end{equation}
For $t\in[0,S]$, $A(t,z)$ measures the vertical distance from the
platform level $t-\Pi(t,z)$ to $-S-t$, as illustrated in
Figure~\ref{fig:channel-geometry}(b).
Appendix~\ref{app:rb-platforms} establishes $1\le A\le4S$.

The well in~\eqref{rb:global} is active precisely when $Z<A$.
To make this condition equivalent to ${d_1(z-C(t))<w(A)}$, we define
$Z\colon\R^d\to[1,\infty)$ by
\[
 Z(t,z)=w^{-1}\bigl(d_1(z-C(t))\bigr)
 =\bigl(1+\|z-C(t)\|^2\bigr)^{\frac{\alpha}{2(\alpha-1)}}.
\]
Appendix~\ref{app:rb-well} shows that on each node interval of duration $X$
defined in Section~\ref{sec:rb-recursive}, $Z<A$ implies $\|z-C(t)\|<4w(X)$.

Along the center curve, $Z(t,C(t))=1$. Substituting this identity
into~\eqref{rb:global} and using~\eqref{rb:depth} and $A\ge1$, we obtain
\[
 -S-t\le g_S(t,C(t))-\frac{d_S(C(t))}{512}\le -S-t+3
~~~\text{for}~~~ t\in[0,S].
\]
\par
\setlength{\intextsep}{6pt}
\setlength{\abovecaptionskip}{4pt}
\begin{figure}[htbp]
\centering
\scalebox{.89}{%
\begin{tikzpicture}[x=.985cm,y=1cm,>=Stealth,font=\small,color=channelink,
  axis/.style={->,thin,channelaxis},
  guide/.style={densely dashed,thin,channelguide},
  profile/.style={channelprimary,line width=1.2pt,line cap=round},
  depth/.style={<->,>=Stealth,semithick}]
  \begin{scope}
    \node[anchor=west,font=\small\bfseries] at (-.32,4.53)
      {(a) Descent along the channel};
    \input{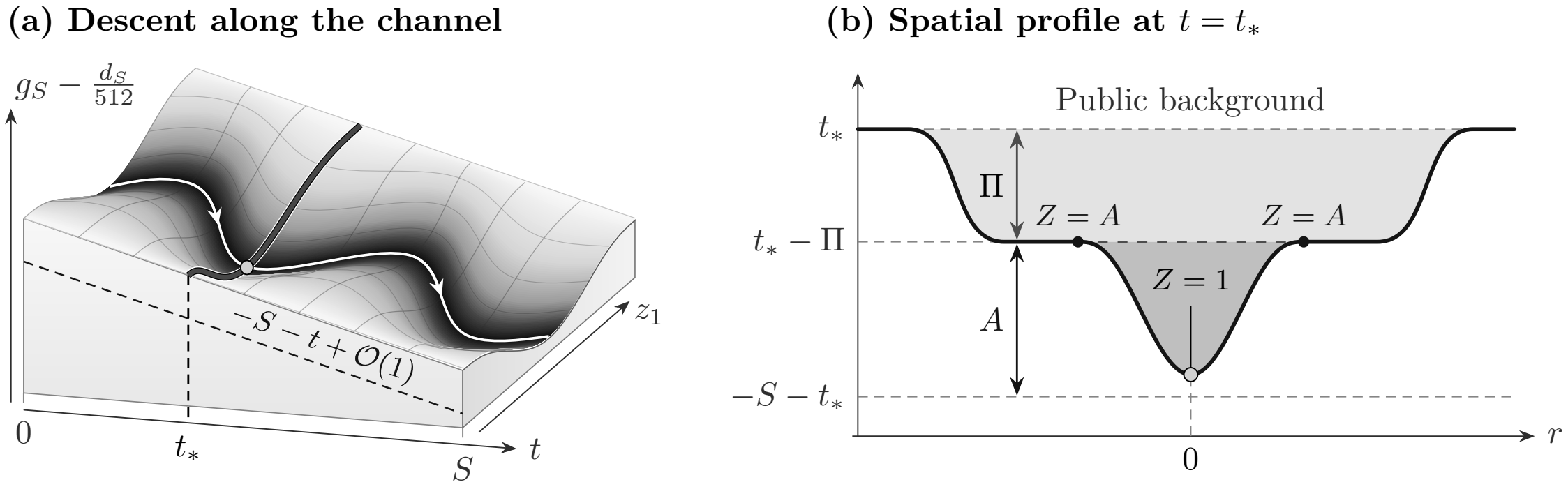}
  \end{scope}

  \begin{scope}[shift={(9.02,0)}]
    \node[anchor=west,font=\small\bfseries] at (-.49,4.53)
      {(b) Spatial profile at $t=t_*$};
    \def\platformprofile{(0,3.39) -- (.55,3.39)
      .. controls (1.12,3.39) and (.98,2.19) .. (1.58,2.19)
      -- (5.62,2.19)
      .. controls (6.22,2.19) and (6.08,3.39) .. (6.65,3.39)
      -- (7.10,3.39)}
    \pgfmathsetmacro{\wellbottom}{2.19-1.65*(.95)^3}
    \def\well{plot[domain=-1:1,samples=81,variable=\u]
      ({3.60+1.22*\u},{2.19-1.65*(.95*(1-\u*\u))^3})}
    \fill[black!11] \platformprofile -- cycle;
    \fill[black!25] \well -- cycle;
    \draw[axis] (0,.12) -- (0,3.99);
    \draw[axis] (-.06,.12) -- (7.32,.12) node[right] {$r$};
    \draw[guide] (0,3.39) -- (7.10,3.39);
    \draw[guide] (0,2.19) -- (1.58,2.19);
    \draw[guide] (0,.54) -- (7.10,.54);
    \draw[guide] (3.60,.12) -- (3.60,\wellbottom);
    \begin{scope}
      \clip (-.1,0) rectangle (2.38,4) (4.82,0) rectangle (7.2,4);
      \draw[profile] \platformprofile;
    \end{scope}
    \draw[channelsecondaryline,dashed,semithick] (2.38,2.19) -- (4.82,2.19);
    \draw[profile] \well;
    \node[left,channelaxis] at (0,3.39) {$t_*$};
    \node[left,channelaxis] at (0,2.19) {$t_*-\Pi$};
    \node[left,channelaxis] at (0,.54) {$-S-t_*$};
    \node[above,channelaxis] at (3.60,3.39) {Public background};
    \draw[depth,channelsecondaryline] (1.72,3.38) -- (1.72,2.21)
      node[midway,left,channelsecondarytext] {$\Pi$};
    \draw[depth,channelprimary] (1.72,2.17) -- (1.72,.55)
      node[midway,left] {$A$};
    \foreach \xx in {2.38,4.82}{
      \fill[channelprimary] (\xx,2.19) circle (1.7pt);
      \node[above,channelprimary,font=\footnotesize] at (\xx,2.23) {$Z=A$};
    }
    \draw[channelaccentline,thin] (3.60,\wellbottom) -- (3.60,1.51);
    \filldraw[fill=channelaccent,draw=channelaccentline,line width=.4pt] (3.60,\wellbottom) circle (2.1pt);
    \node[below,channelink] at (3.60,.12) {$0$};
    \node[channelink,font=\footnotesize] at (3.60,1.79) {$Z=1$};
  \end{scope}
\end{tikzpicture}%
}
\caption{Schematic views of $g_S-d_S/512$.
(a)~The white arrows trace the channel floor as $t$ increases.
Its projection is dashed.
(b)~The profile along $z=C(t_*)+r e_1$ corresponds to the highlighted slice $t=t_*\in(0,S)$ in (a).
The platform leaves depth $A$ above $-S-t_*$, and the well ends at $Z=A$.}
\label{fig:channel-geometry}
\end{figure}

\endgroup

\subsection{The Center Curve and the Platform}
\label{sec:rb-recursive}

We construct $C$ and $\Pi$ from a deterministic recursive partition
of $[0,S]$ and random entrance and exit positions. The center curve $C$
smoothly connects consecutive positions across the gaps. Each child
interval contributes a platform centered at its entrance.

\paragraph{Scales.}
For an interval of length $X\ge S_0$, define the child duration $D$,
scale parameter $R$ for the random displacements, and platform width $W$ by
\begin{equation}\label{rb:scales}
 D=X^{b+\eta},\qquad R=X^b,\qquad W=20D^b,
\end{equation}
where $b:=1-\frac{3}{3d-7}$ and $\eta:=\frac{1}{(3d-7)^3}$.
As $X\to\infty$, $W=o(R)$ and $R=o(D)$ (Appendix~\ref{app:proof-rb-scales}).
The ratio $W/R$ controls the probability of hitting a random entrance
ball in Lemma~\ref{lem:rb-one-query}. In the partition below, we reserve
$16R=o(D)$ units of time per child for connections.

\paragraph{Deterministic time partition.}
Starting with $[0,S]$, we partition each interval of length $X$ as follows.
If $D<S_0$, set $n=0$ and retain the interval as a single \emph{gap}
of length $G=X$. Otherwise, place
$n=\left\lfloor\frac{X}{D+16R}\right\rfloor$ \emph{child intervals}
of length $D$ between $n+1$ equal gaps.
\begin{equation}\label{rb:stage-times}
 \underbrace{G}_{\text{initial gap}},\qquad
 \underbrace{D,\,G,\quad\ldots,\quad D,\,G}_{n\text{ stages}},
 \qquad G=\frac{X-nD}{n+1}.
\end{equation}
Each \emph{stage} consists of a child interval followed by a gap of
length $G\ge8R$ for one smooth connection. We recursively subdivide
only the child intervals. Since $b+\eta<1$, the recursion terminates.

The recursive partition defines a tree whose \emph{nodes} are the
\emph{root} $[0,S]$ and all child intervals. At each node $j$, we measure
time from its left endpoint. For $i\in[n+1]$, let $t_i=iG+(i-1)D$
denote the end of gap $i-1$, so $t_{n+1}=X$. Gap $0$ occupies $[0,t_1]$.
For $i\in[n]$, stage $i$ consists of child $i$ on $[t_i,t_i+D]$ and
its outgoing gap $i$ on $[t_i+D,t_{i+1}]$. A \emph{leaf} has $n=0$ and
consists solely of gap $0$.
By Fact~\ref{fact:rb-leaf-count} in Appendix~\ref{app:proof-rb-scales},
the tree has $\Theta(S)$ leaves.

Figure~\ref{fig:time-tree} illustrates the nesting of stages across levels.
Since only child intervals are subdivided, the gaps across all levels
cover $[0,S]$ with pairwise disjoint interiors. Let $\mathcal G$ denote
the set of all gaps. We write $e=(j,i)$ for gap $i$ of node $j$ and
$T_e$ for its right endpoint in $[0,S]$.

\begin{figure}[htbp]
\centering
\begin{tikzpicture}[x=1cm,y=1cm,>=Stealth,font=\small,color=channelink,
  kept/.style={fill=#1,draw=white,line width=.6pt},
  cut/.style={fill=white,draw=#1,line width=.5pt},
  bracket/.style={channelaxis,line width=.5pt}]
 \def\rowheight{.46}
 \def\rootrow{2.75}
 \def\childrow{1.80}
 \def\leafrow{.85}
 \def\stripheight{.30}
 \newcommand{\keptgap}[6]{%
   \fill[#4!7] (#1,\stripheight) rectangle (#2,#3);
   \path[kept=#4] (#1,#3) rectangle (#2,#3+\rowheight);
   \node[#6,font=\footnotesize] at ({(#1+#2)/2},#3+.5*\rowheight) {#5};
   \path[kept=#4] (#1,0) rectangle (#2,\stripheight);
 }
 \newcommand{\cutchild}[6]{%
   \draw[#4!60,line width=.4pt,densely dashed] (#1,#3) -- (#1,#6+\rowheight)
     (#2,#3) -- (#2,#6+\rowheight);
   \draw[#4,line width=.5pt,-{Stealth[length=3.6pt,width=3.2pt]}]
     ({(#1+#2)/2},#3) -- ({(#1+#2)/2},#6+\rowheight+.07);
   \path[cut=#4] (#1,#3) rectangle (#2,#3+\rowheight);
   \node[#4!65!black,font=\footnotesize] at ({(#1+#2)/2},#3+.5*\rowheight) {#5};
 }
 \foreach \a/\b/\i in {0/1.2/0,6.2/7.4/1,12.4/13.6/2}{
   \keptgap{\a}{\b}{\rootrow}{channelprimary}{Gap \i}{white}
 }
 \cutchild{1.2}{6.2}{\rootrow}{channelprimary}{Child 1 (node $j$)}{\childrow}
 \cutchild{7.4}{12.4}{\rootrow}{channelprimary}{Child 2}{\childrow}
 \foreach \a in {1.2,7.4}{
   \foreach \l/\i in {0/0,2.15/1,4.3/2}{
     \keptgap{\a+\l}{\a+\l+.7}{\childrow}{channelsecondary}{\i}{channelink}
   }
   \foreach \l/\i in {.7/1,2.85/2}{
     \cutchild{\a+\l}{\a+\l+1.45}{\childrow}{channelsecondary}{Child \i}{\leafrow}
     \keptgap{\a+\l}{\a+\l+1.45}{\leafrow}{channelaccent}{Gap 0}{channelink}
   }
 }
 \foreach \x/\lab in {.6/G,3.7/D,6.8/G,9.9/D,13/G}{
   \node[channelaxis] at (\x,\rootrow+\rowheight+.21) {$\lab$};
 }
 \foreach \a/\b/\lab in {1.2/7.4/Stage 1,7.4/13.6/Stage 2}{
   \draw[bracket] (\a+.05,\rootrow+\rowheight+.47) -- ++(0,.15)
     -- (\b-.05,\rootrow+\rowheight+.62)
     node[midway,fill=white,inner xsep=4pt,inner ysep=1pt,font=\footnotesize] {\lab}
     -- ++(0,-.15);
 }
 \foreach \y/\lab in {\rootrow/Root,\childrow/Children,\leafrow/Leaves}{
   \node[anchor=east,channelaxis,font=\footnotesize] at (-.18,\y+.5*\rowheight) {\lab};
 }
 \node[anchor=east,channelaxis,font=\footnotesize] at (-.18,.5*\stripheight)
   {Gaps $\mathcal G$};
 \foreach \y/\lab in {\rootrow/2,\childrow/2,\leafrow/0}{
   \node[anchor=west,channelaxis,font=\footnotesize] at (13.75,\y+.5*\rowheight)
     {$n=\lab$};
 }
 \node[channelink,font=\footnotesize] at (3.7,.5*\stripheight) {$e$};
 \draw[channelsecondarytext,line width=.5pt] (4.05,0) -- (4.05,-.28) node[below=1pt] {$T_e$};
 \draw[->,channelaxis,line width=.55pt] (0,-.2) -- (14.05,-.2) node[right] {$t$};
 \foreach \x/\lab in {0/0,1.2/t_1,6.2/{t_1+D},7.4/t_2,12.4/{t_2+D},13.6/S}{
   \draw[channelaxis] (\x,-.12) -- (\x,-.28) node[below=1pt] {$\lab$};
 }
\end{tikzpicture}
\caption{Schematic of the recursive time partition with two children per internal node.
Each white block represents a child interval expanded in the next row.
The bottom strip shows all gaps, shaded by level.
The marked gap $e=(j,1)$ ends at $T_e$, the start of the second child interval of $j$.}
\label{fig:time-tree}
\end{figure}
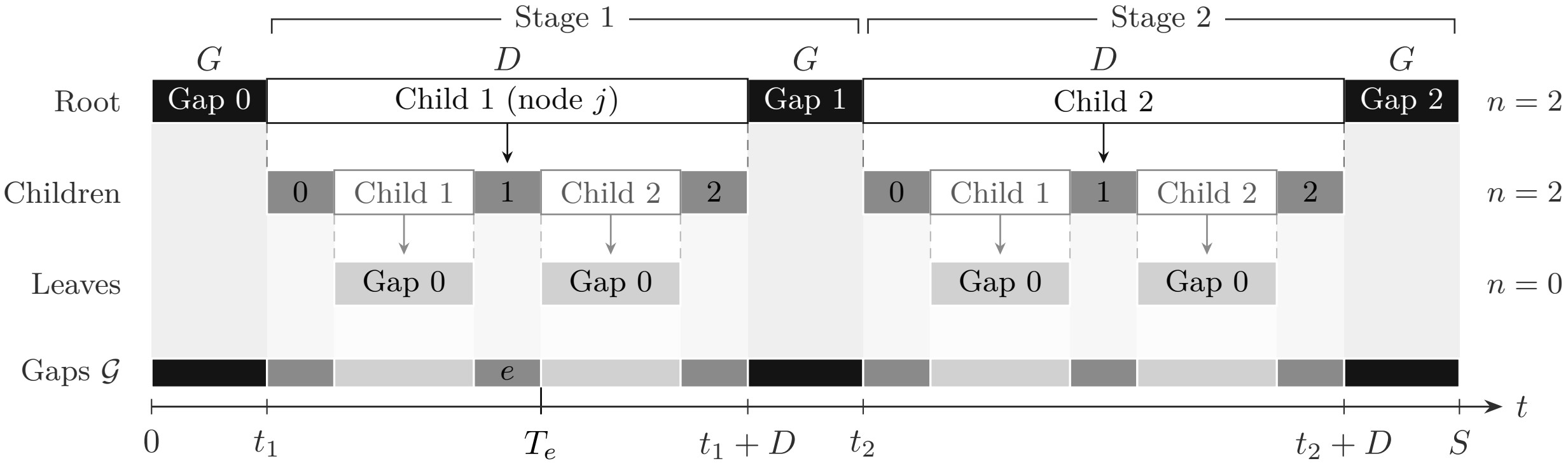

\begin{figure}[tbp]
\centering
\begin{tikzpicture}[x=1cm,y=.82cm,>=Stealth,font=\small,color=channelink,
  axis/.style={->,thin,channelaxis},
  guide/.style={densely dashed,thin,channelguide},
  trace/.style={#1,line width=1.1pt,line cap=round,line join=round},
  entry/.style={circle,inner sep=0pt,minimum size=3pt,fill=#1},
  ends/.style={circle,inner sep=0pt,minimum size=4pt,fill=white,
               draw=channelprimary,line width=.9pt},
  bracket/.style={channelaxis,line width=.5pt}]
 \def\xb{2.8}
 \def\striplow{2.62}
 \def\striphigh{2.98}
 \def\pace{.36}
 \newcommand{\childtrace}[7]{%
   \begin{scope}[shift={(#1,#2)},rounded corners=.4pt]
     \draw[trace=channelsecondaryline] (0,0) -- ({.28-\pace*abs(#3)},0) -- (.28,#3) -- (.33,#3);
     \draw[trace=black!52] (.33,#3) -- ({.78-\pace*abs((#4)-(#3))},#3)
       -- (.78,#4) -- (.81,#4);
     \draw[trace=channelsecondaryline] (.81,#4) -- ({1.09-\pace*abs((#5)-(#4))},#4)
       -- (1.09,#5) -- (1.14,#5);
     \draw[trace=black!52] (1.14,#5) -- ({1.59-\pace*abs((#6)-(#5))},#5)
       -- (1.59,#6) -- (1.62,#6);
     \draw[trace=channelsecondaryline] (1.62,#6) -- ({1.90-\pace*abs((#7)-(#6))},#6)
       -- (1.90,#7) -- (1.95,#7);
   \end{scope}
 }
 \foreach \lo/\hi in {1/2,-2/-1}{
   \fill[channelprimary!7] (\xb,\lo) rectangle (\xb+10.8,\hi);
   \filldraw[fill=channelprimary!14,draw=channelprimary!55,line width=.4pt]
     (-1.75,\lo) rectangle (1.75,\hi);
 }
 \foreach \a in {2.3,6.55}{
   \fill[channelsecondaryline,opacity=.16] (\xb+\a,-2.3) rectangle (\xb+\a+1.95,\striplow);
 }
 \draw[axis] (\xb,-2.55) -- (\xb,2.5) node[left,inner sep=2pt] {$z_1$};
 \foreach \y/\lab in {-2/-2R,-1/-R,0/0,1/R,2/2R}{
   \draw[channelaxis] (\xb,\y) -- (\xb-.08,\y) node[left] {$\lab$};
 }
 \draw[guide] (-1.75,0) -- (1.75,0) (\xb,0) -- (\xb+10.8,0);
 \node[anchor=west,font=\small\bfseries] at (-1.83,3.85) {(a) Sampled positions};
 \draw[bracket] (-1.75,-2.2) -- ++(0,-.12) -- (1.75,-2.32)
   node[midway,below=1pt,font=\footnotesize] {$B_{d-2}(0,R)$} -- ++(0,.12);
 \foreach \x/\y in {-.85/1.3,1.15/-1.6}{
   \filldraw[fill=black!32,draw=channelsecondaryline,line width=.4pt]
     (\x-.385,\y+.22) rectangle (\x+.385,\y+.44);
 }
 \draw[trace=channelprimary] (0,0) -- (-.85,1.3);
 \draw[trace=channelprimary] (-.6,1.63) -- (1.15,-1.6);
 \draw[trace=channelprimary] (1.35,-1.28) -- (1.0,1.5);
 \draw[trace=channelprimary,-{Stealth[length=4.4pt,width=3.8pt]}] (0,0) -- (-.49,.75);
 \draw[trace=channelprimary,-{Stealth[length=4.4pt,width=3.8pt]}] (-.6,1.63) -- (.36,-.14);
 \draw[trace=channelprimary,-{Stealth[length=4.4pt,width=3.8pt]}] (1.35,-1.28) -- (1.16,.23);
 \draw[trace=channelsecondaryline] (-.85,1.3) -- (-.6,1.63);
 \draw[trace=channelsecondaryline] (1.15,-1.6) -- (1.35,-1.28);
 \foreach \x/\y in {-.85/1.3,-.6/1.63,1.15/-1.6,1.35/-1.28}{
   \node[entry=channelsecondaryline] at (\x,\y) {};
 }
 \node[ends] at (0,0) {};
 \node[ends] at (1.0,1.5) {};
 \node[below left,inner sep=1.5pt] at (-.03,-.03) {$0$};
 \node[left,inner sep=2.5pt] at (-.85,1.28) {$u_1$};
 \node[right,inner sep=2pt] at (-.52,1.69) {$v_1$};
 \node[left,inner sep=2.5pt] at (1.15,-1.66) {$u_2$};
 \node[left,inner sep=2pt] at (.75,-1.24) {$v_2$};
 \node[left,inner sep=3pt] at (1.0,1.52) {$u_3$};
 \node[anchor=west,font=\small\bfseries] at (\xb-.05,3.85)
   {(b) First coordinate of the center};
 \foreach \a/\b in {0/2.3,4.25/6.55,8.5/10.8}{
   \fill[channelprimary] (\xb+\a,\striplow) rectangle (\xb+\b,\striphigh);
 }
 \foreach \a in {2.3,6.55}{
   \foreach \l/\w/\c in {0/.33/channelsecondary,.33/.48/channelaccent,.81/.33/channelsecondary,
                         1.14/.48/channelaccent,1.62/.33/channelsecondary}{
     \fill[\c] (\xb+\a+\l,\striplow) rectangle (\xb+\a+\l+\w,\striphigh);
   }
   \foreach \l in {.33,.81,1.14,1.62}{
     \draw[white,line width=.6pt] (\xb+\a+\l,\striplow) -- (\xb+\a+\l,\striphigh);
   }
 }
 \foreach \x in {2.3,4.25,6.55,8.5}{
   \draw[white,line width=.6pt] (\xb+\x,\striplow) -- (\xb+\x,\striphigh);
 }
 \foreach \x/\lab in {1.15/Gap 0,3.275/Child 1,5.4/Gap 1,7.525/Child 2,9.65/Gap 2}{
   \node[channelaxis,font=\footnotesize] at (\xb+\x,3.3) {\lab};
 }
 \fill[channelprimary!27] (\xb+4.6932,1.63) -- (\xb+5.0532,1.63)
   -- (\xb+6.0,-1) -- (\xb+6.0,-2) -- cycle;
 \draw[channelprimary!60,densely dashed,line width=.4pt]
   (\xb+4.6932,1.63) -- (\xb+6.0,-2) (\xb+5.0532,1.63) -- (\xb+6.0,-1);
 \draw[guide] (\xb+4.42,-1.6) -- (\xb+6.0,-1.6);
 \draw[<->,channelaxis,semithick] (\xb+4.42,1.57) -- (\xb+4.42,-1.6)
   node[pos=.7,right,inner sep=2pt] {$L_e$};
 \draw[bracket] (\xb+6.0,-.93) -- ++(0,.12) -- (\xb+6.55,-.81)
   node[midway,above=1pt,font=\footnotesize] {$2W$} -- ++(0,-.12);
 \begin{scope}[rounded corners=1.6pt]
   \draw[trace=channelprimary] (\xb,0) -- (\xb+1.282,0) -- (\xb+1.75,1.3) -- (\xb+2.3,1.3);
   \draw[trace=channelprimary] (\xb+4.25,1.63) -- (\xb+4.8372,1.63)
     -- (\xb+6.0,-1.6) -- (\xb+6.55,-1.6);
   \draw[trace=channelprimary] (\xb+8.5,-1.28) -- (\xb+9.2492,-1.28)
     -- (\xb+10.25,1.5) -- (\xb+10.8,1.5);
 \end{scope}
 \childtrace{\xb+2.3}{1.3}{.33}{.39}{-.33}{-.27}{.33}
 \childtrace{\xb+6.55}{-1.6}{.30}{.36}{-.35}{-.29}{.32}
 \foreach \x/\y in {2.3/1.3,4.25/1.63,6.55/-1.6,8.5/-1.28}{
   \node[entry=channelsecondaryline] at (\xb+\x,\y) {};
 }
 \node[ends] at (\xb,0) {};
 \node[ends] at (\xb+10.8,1.5) {};
 \node[above,inner sep=3pt] at (\xb+2.02,1.3) {$u_1$};
 \node[above,inner sep=3pt] at (\xb+4.46,1.63) {$v_1$};
 \node[below,inner sep=3pt] at (\xb+6.28,-1.6) {$u_2$};
 \node[below,inner sep=3pt] at (\xb+8.8,-1.28) {$v_2$};
 \node[above,inner sep=3pt] at (\xb+10.5,1.5) {$u_3$};
 \draw[axis] (\xb,-2.55) -- (\xb+11.25,-2.55) node[right] {$\tau$};
 \foreach \x/\lab in {2.3/t_1,4.25/{t_1+D},6.55/t_2,8.5/{t_2+D},10.8/X}{
   \draw[channelaxis] (\xb+\x,-2.47) -- (\xb+\x,-2.63) node[below=1pt] {$\lab$};
 }
\end{tikzpicture}
\caption{Center curve at a node with two children.
(a)~The large rectangles show where $u_1,u_2,u_3$ are sampled. The small
rectangles show the possible exits $v_i$ for each entrance $u_i$.
(b)~The shading in gap~$1$ shows the possible descents from $v_1$
as $(u_2)_1$ varies, all ending at $t_2-2W$.}
\label{fig:center-curve}
\end{figure}
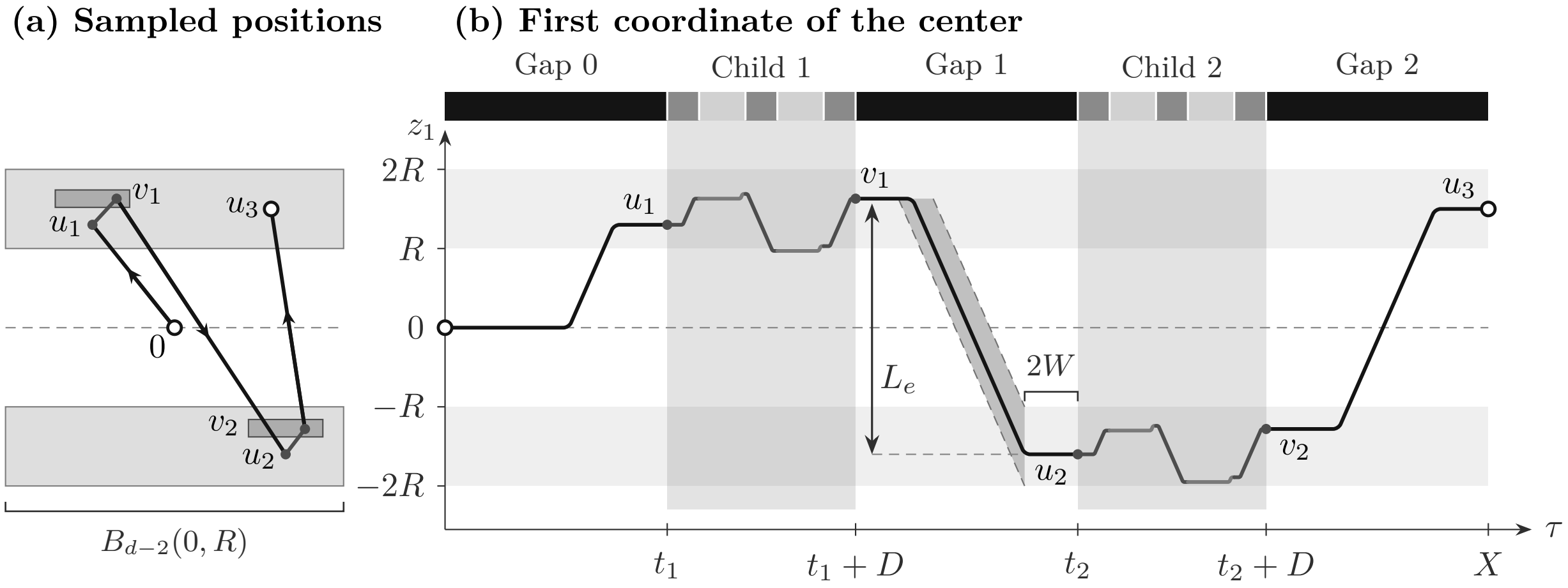

\paragraph{Entrances, exits, and the center curve.}
The \emph{entrance} and \emph{exit} of a node are the positions of the
center in $\R^{d-1}$ at the start and end of its interval.
The root's entrance is the origin.
At each node $j$, we measure positions relative to its entrance.
Let $u_1,\ldots,u_n$ denote the entrances of its children and $u_{n+1}$
the exit of $j$. The vectors so defined over all nodes are
mutually~independent,~with
\begin{equation}\label{rb:entrances}
 (-1)^{n+1-i}u_i\ \sim\
 \operatorname{Unif}\bigl([R,2R]\times B_{d-2}(0,R)\bigr),
 \qquad i\in[n+1].
\end{equation}
The first coordinates alternate in sign, so
$\lvert(u_{i+1}-u_i)_1\rvert\ge 2R$ for $i\in[n]$.
Let $v_i$ denote the exit of child $i$ in the same coordinates and
$V_i$ the displacement from its entrance to its exit. Since child $i$
has duration $D$, applying~\eqref{rb:entrances} with $R$ replaced by $D^b$ gives
\begin{equation}\label{rb:child-exits}
 V_i\sim\operatorname{Unif}\bigl([D^b,2D^b]\times B_{d-2}(0,D^b)\bigr),
 \qquad v_i=u_i+V_i,\qquad i\in[n].
\end{equation}

The center curve is a $C^2$ parametrization of a polygonal path.
On each gap $e=(j,i)\in\mathcal G$, the center moves along the line
segment from $v_i$ to $u_{i+1}$ in the coordinates of node $j$, with
$v_0=0$. Set $y_e=u_{i+1}-v_i$ and $L_e=|(y_e)_1|$.
Appendix~\ref{app:rb-entrances} establishes $R\le L_e\le5R$ and
$\|y_e\|\le7R$. Let $\theta_e(t)\in[0,L_e]$ denote the distance
traveled in the first coordinate by time $t$. Then $\theta_e(t)/L_e$
is the fraction of the segment traversed. Summing the corresponding
displacements, we define the \emph{center curve} $C\colon\R\to\R^{d-1}$ by
\begin{equation}\label{rb:center}
 C(t):=\sum_{e\in\mathcal G}\frac{\theta_e(t)}{L_e}\,y_e,\qquad
 \theta_e(t):=p_X\bigl(L_e-p_X(T_e-t-2W)\bigr),
\end{equation}
where $X$ and $W$ are the scales of node $j$ for each gap $e=(j,i)$.
Since $w(X)<L_e$ and $L_e+2W<G$ by Appendix~\ref{app:rb-curve},
$\frac{\theta_e(t)}{L_e}\,y_e=\left\{
\begin{smallmatrix*}[l]
 0,   & t\le T_e-G,\\
 y_e, & t\ge T_e-2W
\end{smallmatrix*}\right.$.
Thus $C(t)=\left\{
\begin{smallmatrix*}[l]
 0,    & t\le 0,\\
 C(S), & t\ge S
\end{smallmatrix*}\right.$.
Appendix~\ref{app:rb-curve} verifies that $C$ passes through all entrances
and exits and bounds its velocity and acceleration.
Figure~\ref{fig:center-curve} shows a node with two children.

\begin{figure}[!htbp]
\centering
\setlength{\abovecaptionskip}{4pt}
\scalebox{.94}{%
\begin{tikzpicture}[x=.875cm,y=.765cm,>=Stealth,font=\footnotesize,color=channelink,
  axis/.style={->,thin,channelaxis},
  guide/.style={densely dashed,thin,channelguide},
  trace/.style={#1,line width=.9pt,line cap=round,line join=round},
  entry/.style={circle,inner sep=0pt,minimum size=3pt,fill=#1},
  bracket/.style={channelaxis,line width=.4pt},
  dimension/.style={{Stealth[length=2.2pt,width=2.4pt]}-{Stealth[length=2.2pt,width=2.4pt]},
                    line width=.45pt}]
 \def\striplow{1.77}
 \def\striphigh{2.21}
 \newcommand{\platform}[8]{%
   \fill[#6] (#1-#4,#2) -- (#1,#2+2*#3) -- (#1,#2-2*#3) -- cycle;
   \fill[#6] (#1,#2-2*#3) rectangle (#5-.5*#4,#2+2*#3);
   \shade[left color=#6,right color=#8] (#5-.5*#4,#2-2*#3) rectangle (#5,#2+2*#3);
   \fill[#7] (#1-.5*#4,#2) -- (#1,#2+#3) -- (#1,#2-#3) -- cycle;
   \fill[#7] (#1,#2-#3) rectangle (#5-.5*#4,#2+#3);
   \shade[left color=#7,right color=#8] (#5-.5*#4,#2-#3) rectangle (#5,#2+#3);
 }
 \foreach \a/\b/\c in {0/2.6/channelprimary,2.6/3.5/channelsecondary,3.5/5.35/channelaccent,
     5.35/6.25/channelsecondary,6.25/8.1/channelaccent,8.1/9.0/channelsecondary,
     9.0/11.8/channelprimary,11.8/12.7/channelsecondary,12.7/13.6/channelaccent}{
   \fill[\c] (\a,\striplow) rectangle (\b,\striphigh);
 }
 \foreach \x in {2.6,3.5,5.35,6.25,8.1,9.0,11.8,12.7}{
   \draw[white,line width=.6pt] (\x,\striplow) -- (\x,\striphigh);
 }
 \node[channelink,font=\scriptsize] at (4.425,.5*\striplow+.5*\striphigh) {$j'$};
 \node[channelink,font=\scriptsize] at (7.175,.5*\striplow+.5*\striphigh) {$j''$};
 \foreach \x/\lab in {1.3/Gap 0,5.8/Child 1 (node $j$),10.4/Gap 1,
                      12.7/Child 2}{
   \node[channelaxis] at (\x,2.52) {\lab};
 }
 \begin{scope}
   \clip (0,-2.3) rectangle (13.6,1.2);
   \platform{2.6}{0}{.42}{.6}{11.8}{black!9}{black!21}{white}
   \platform{11.8}{-1.95}{.42}{.6}{20}{black!9}{black!21}{white}
   \platform{3.5}{.22}{.07}{.1}{6.25}{black!33}{black!46}{black!21}
   \platform{6.25}{-.22}{.07}{.1}{9.0}{black!33}{black!46}{black!21}
   \platform{12.7}{-1.73}{.07}{.1}{20}{black!33}{black!46}{black!21}
   \begin{scope}[rounded corners=1.6pt]
     \draw[trace=channelprimary] (.357,-2.3) -- (2.0,0) -- (2.6,0);
     \draw[trace=channelprimary] (9.0,.25) -- (9.629,.25) -- (11.2,-1.95) -- (11.8,-1.95);
   \end{scope}
   \begin{scope}[rounded corners=.8pt]
     \draw[trace=channelsecondaryline] (2.6,0) -- (3.243,0) -- (3.4,.22) -- (3.5,.22);
     \draw[trace=channelaccentline] (3.5,.22) -- (5.277,.22) -- (5.32,.28) -- (5.35,.28);
     \draw[trace=channelsecondaryline] (5.35,.28) -- (5.793,.28) -- (6.15,-.22) -- (6.25,-.22);
     \draw[trace=channelaccentline] (6.25,-.22) -- (8.027,-.22) -- (8.07,-.16) -- (8.1,-.16);
     \draw[trace=channelsecondaryline] (8.1,-.16) -- (8.607,-.16) -- (8.9,.25) -- (9.0,.25);
     \draw[trace=channelsecondaryline] (11.8,-1.95) -- (12.443,-1.95) -- (12.6,-1.73)
       -- (12.7,-1.73);
     \draw[trace=channelaccentline] (12.7,-1.73) -- (13.6,-1.73);
   \end{scope}
 \end{scope}
 \node[entry=channelsecondaryline] at (2.6,0) {};
 \draw[axis] (0,-2.3) -- (0,1.5) node[left,inner sep=2pt] {$z_1$};
 \draw[channelaxis] (0,0) -- (-.08,0) node[left] {$(U_j)_1$};
 \draw[guide] (0,0) -- (2.0,0);
 \draw[bracket] (2.0,1.01) -- ++(0,.10) -- (2.6,1.11)
   node[midway,above=0pt,font=\scriptsize] {$2W_j$} -- ++(0,-.10);
 \draw[bracket] (11.5,1.01) -- ++(0,.10) -- (11.8,1.11)
   node[midway,above=0pt,font=\scriptsize] {$W_j$} -- ++(0,-.10);
 \draw[guide] (9.0,0) -- (11.5,0);
 \draw[dimension,channelaxis] (10.53,0) -- (10.53,.42)
   node[midway,left,inner sep=2pt,font=\scriptsize] {$W_j$};
 \draw[dimension,channelaxis] (10.89,0) -- (10.89,.84)
   node[pos=.57,right,inner sep=2pt,font=\scriptsize] {$2W_j$};
 \node[channelsecondarytext,font=\scriptsize] at (4.3,-.145) {Plateau of $j$};
 \node[channelsecondarytext,font=\scriptsize] at (4.3,-.63) {Wall};
 \node[channelsecondarytext,font=\scriptsize] at (12.95,-.65) {Next platform};
 \draw[axis] (0,-2.3) -- (14.05,-2.3) node[right] {$t$};
 \foreach \x/\top/\lab in {2.6/1.01/a_j,9.0/\striplow/{a_j+S_j},11.8/1.01/b_j}{
   \draw[guide] (\x,\top) -- (\x,-2.3);
   \draw[channelaxis] (\x,-2.3) -- ++(0,-.07) node[below,inner sep=2pt] {$\lab$};
 }
\end{tikzpicture}%
}
\caption{The supports of the leaf platforms $j'$ and $j''$ lie within the plateau of $j$.}
\label{fig:platforms}
\end{figure}
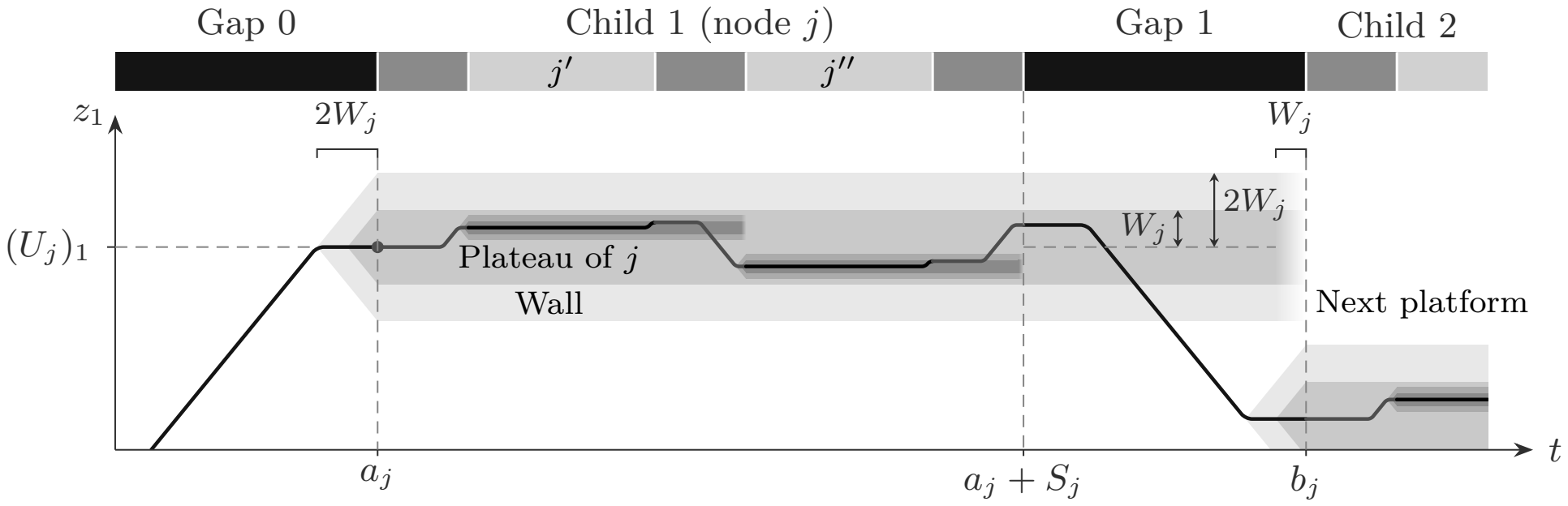

\paragraph{The platform.}
By~\eqref{rb:depth}, $A(t,z)=S+2t-\Pi(t,z)$ for $t\in[0,S]$.
We choose the platform heights so that the target depth has the same
form at every level of the recursion. At a node of duration $X$, the
target depth is $X+2\tau$ at local time $\tau\in[0,X]$.
For its $i$th child $j$, we set
\[
 P_j:=\underbrace{X+2\tau}_{\mathclap{\text{parent target depth}}}
 \quad-\quad
 \underbrace{[D+2(\tau-t_i)]}_{\mathclap{\text{child target depth}}}
 =X+2t_i-D,\qquad \tau\in[t_i,t_i+D].
\]
Let $[a_j,a_j+S_j]$ denote the interval of node $j$ and $\mathcal P_j$
the set of nonroot nodes on the path from the root to $j$.
Summing the platform heights along this path gives
\begin{equation}\label{rb:telescope}
 S+2t-\sum_{r\in\mathcal P_j}P_r=S_j+2(t-a_j).
\end{equation}
Write $U_j:=C(a_j)$ for the entrance of node $j$.
For each nonroot node $j$, let $b_j$ denote the end of its outgoing gap
and set $W_j:=20S_j^b$. We define the \emph{platform field} $\Pi$ by
\begin{equation}\label{rb:platforms}
 \Pi(t,z):=\sum_{j\ne\mathrm{root}} P_j\,
 s\left(\frac{b_j-t}{W_j}\right)
 s\left(2-\frac{d_{S_j}(z-U_j)+p_{S_j}(a_j-t)}{W_j}\right).
\end{equation}
The second cutoff vanishes if $t\le a_j-2W_j$ or $d_{S_j}(z-U_j)\ge2W_j$.
By~\eqref{rb:center}, the center has reached $U_j$ by time $a_j-2W_j$.
Throughout $[a_j,a_j+S_j]$, the $j$th summand is independent of $t$
and equals $P_j$ on the \emph{plateau} $d_{S_j}(z-U_j)\le W_j$.
The first cutoff decreases from one to zero on $[b_j-W_j,b_j]$.
Figure~\ref{fig:platforms} illustrates the platform supports.
Appendix~\ref{app:rb-platforms} identifies the platforms that can
contribute at a point and bounds the local depth and its derivatives.

\subsection{Properties of the Hard Family}
\label{sec:rb-basic-properties}

We establish the properties of $g_S$ needed for the lower bound in
Section~\ref{sec:lower-bound}. Lemma~\ref{lem:rb-scales} compares the
scales of the construction, and Lemma~\ref{lem:rb-stage-geometry} limits
what a single query can reveal. Lemma~\ref{lem:rb-regularity} bounds
the initial gap and the $\beta$-H\"older seminorm of $\nabla g_S$.
Lemma~\ref{lem:rb-localization} shows that the gradient can be small
only near the channel exit.

The bounds below hold uniformly over all realizations of $g_S$, with
implicit constants depending only on $d$ and $\beta$.
We prove Lemma~\ref{lem:rb-scales} in Appendix~\ref{app:proof-rb-scales}.

\begin{restatable}[Scale estimates]{lemma}{scaleEstimates}\label{lem:rb-scales}
\addtolength{\abovedisplayskip}{-4.5pt}
\addtolength{\belowdisplayskip}{-4.5pt}
As $X\to\infty$, we have
\[
 w(D)=o(w(X)),\quad w(X)=o(W),\quad W=o(R),\quad R=o(D),\quad D=o(X).
\]
Moreover, $w(X)^2=o(Ww(D))$, $\frac{w(D)}{D^b}\le\frac{D^b}{R}$, and
\begin{equation}\label{rb:margins}
 X\left(\frac{W}{R}\right)^{d-1}
 +D\frac{w(X)}{R}\left(\frac{w(X)}{D^b}\right)^{d-2}
 \lesssim X^{-\eta}.
\end{equation}
\end{restatable}

Each child uses the finer smoothing scale $w(D)$. During its interval,
$w(X)=o(W)$ keeps the well on its plateau, while $W=o(R)$ separates
adjacent platforms. Since $R=o(D)$ and $D=o(X)$, the number of children
tends to infinity and their intervals cover all but $o(X)$ of the parent interval.

Fact~\ref{fact:rb-depth-derivatives} uses $w(X)^2=o(Ww(D))$ to bound
the gradient and Hessian of $\Pi$. In Lemma~\ref{lem:rb-one-query},
$\frac{w(D)}{D^b}\le\frac{D^b}{R}=\frac{W}{20R}$ lets us use the same
probability bound for hitting an entrance ball and for hitting the well
while the center waits at a child's exit. Section~\ref{sec:lower-bound}
uses~\eqref{rb:margins} to bound the probability of skipping a fixed leaf
at an ancestor of duration $X$ by $\mathcal{O}(X^{-\eta})$.

Each summand $\Pi_r$ in~\eqref{rb:platforms} depends on the random draws
only through the entrance $U_r$. When $Z\ge A$, the well and its gradient
vanish by~\eqref{rb:global}, so
$\mathcal O_{g_S}(t,z)=\mathcal O_{B_S-\Pi}(t,z)$.
The reply may therefore still depend on the entrances of the nonzero platforms.
Lemma~\ref{lem:rb-stage-geometry}, proved in Appendix~\ref{app:proof-rb-stage-geometry},
identifies which platforms can be nonzero and localizes the well on child
intervals and gaps.

\Needspace{8\baselineskip}
\begin{restatable}[Locality of oracle replies]{lemma}{oracleLocality}\label{lem:rb-stage-geometry}
Fix a node $j$ of duration $X$.
\begin{enumerate}[label=\textup{(\roman*)},align=left,widest=ii,leftmargin=0pt,itemindent=*,nosep]
 \item \textup{\textbf{(Child interval)}} Let $k$ be a child of $j$.
 If $t\in[a_k,a_k+D]$ and $d_D(z-U_k)>W$, then
 \[
   Z(t,z)\ge A(t,z)~~~\text{and}~~~
   \Pi(t,z)=\sum_{r\in\mathcal P_j}\Pi_r(t,z)+\Pi_k(t,z).
 \]
 \item \textup{\textbf{(Gap)}} Let $e$ be a gap of $j$ and let $\mathcal I_e$
 denote the set of adjacent children. If $t\in[T_e-G,T_e]$, then
 \[
   \Pi(t,z)=\sum_{r\in\mathcal P_j}\Pi_r(t,z)+\sum_{k\in\mathcal I_e}\Pi_k(t,z)
   ~~~\text{and}~~~
   Z(t,z)<A(t,z)\ \Longrightarrow\ \|z-C(t)\|<4w(X).
 \]
\end{enumerate}
\end{restatable}

Since each $\Pi_r$ is nonnegative, its gradient vanishes wherever $\Pi_r=0$.
In (i), a query with $W<d_D(z-U_k)<2W$ misses the well but still satisfies
$\Pi_k(t,z)>0$ by~\eqref{rb:platforms}. If $\|z-U_k\|>2W$, only the
platforms on $\mathcal P_j$ can contribute. In a gap between two children,
the reply may still depend on the preceding child's entrance even if
the query misses both the well and the incoming platform.

By Appendix~\ref{app:rb-platforms}, at most one platform has a nonzero
gradient at any point. Lemma~\ref{lem:rb-regularity} gives the bounds
needed to rescale $g_S$ into $\mathcal F_{d,\beta}(1,1)$.
Its proof is given in Appendix~\ref{app:proof-rb-regularity}.

\begin{restatable}[Regularity and initial gap]{lemma}{regularityAndGap}\label{lem:rb-regularity}
For every realization, $g_S\in C^2(\R^d)$ and
\[
 g_S(0)-\inf g_S\le3S,\qquad
 [\nabla g_S]_\beta\le C_*\frac{S}{w(S)^{1+\beta}}
\]
for a constant $C_*$ depending only on $d,\beta$.
\end{restatable}

Lemma~\ref{lem:rb-regularity} controls the smoothness of $\nabla g_S$.
We next show that $\|\nabla g_S\|$ is uniformly bounded away from zero
except near the exit $C(S)$. The proof of Lemma~\ref{lem:rb-localization}
is given in Appendix~\ref{app:proof-rb-localization}.

\begin{restatable}[Localization of small gradients]{lemma}{gradientLocalization}\label{lem:rb-localization}
Let $\delta=1/4096$. If $\|\nabla g_S(t,z)\|\le\delta$, then
\[
 S<t<S+w(S),\qquad Z(t,z)<A(t,z),\qquad \text{and}\qquad\|z-C(S)\|<4w(S).
\]
\end{restatable}

\section{Lower Bound}
\label{sec:lower-bound}

For randomized algorithms, the hard family of
Section~\ref{sec:riverbed-hard-family} gives the following lower bound.

\begin{restatable}[\textbf{Randomized first-order lower bound}]{theorem}{firstOrderLowerBound}
\label{thm:main}
Fix $\beta\in(0,1]$. There exist $c_\beta,\varepsilon_\beta>0$ such that, for every $d\ge 7$ and $0<\varepsilon\le\varepsilon_\beta$,
\[
  \mathcal C_{d,\beta}(\varepsilon,1,1)
  \ge c_\beta\,
  \varepsilon^{-\min\{(d-1)/3,\,(1+\beta)/\beta\}}.
\]
\end{restatable}

\begin{corollary}[\textbf{General smoothness and initial gap}]
\label{cor:lower-bound-general-parameters}
For $0<\beta\le1$, $d\ge7$, $L,\Delta>0$ and
$0<\varepsilon\le\varepsilon_\beta L^{1/(1+\beta)}\Delta^{\beta/(1+\beta)}$,
we have
\[
  \mathcal C_{d,\beta}(\varepsilon,L,\Delta)
  \ge c_\beta
  \left(
    \frac{L^{1/(1+\beta)}\Delta^{\beta/(1+\beta)}}{\varepsilon}
  \right)^{\min\{(d-1)/3,\,(1+\beta)/\beta\}}.
\]
\end{corollary}

\begin{proof}[Proof of Corollary~\ref{cor:lower-bound-general-parameters}]
Apply Theorem~\ref{thm:main} at the normalized accuracy in Lemma~\ref{lmm:normal}.
\end{proof}

To prove Theorem~\ref{thm:main}, we measure progress by counting the
leaves of the recursive time partition in chronological order.
By Fact~\ref{fact:rb-leaf-count}, their number is $N=\Theta(S)$.
We scan the queries in the order they are made and the output
last. Each scan counts only the next uncounted leaf unless it hits a
future stage or a connection. Such a hit counts a block of consecutive
leaves, which we call \emph{skipped}. By the localization property of
Lemma~\ref{lem:rb-localization}, a successful run must count all $N$
leaves and hence skip at least $N-q-1$ leaves if it makes at most $q$
queries, as shown in Lemma~\ref{lem:rb-progress}. To bound the expected
number of skipped leaves under adaptive queries, we apply the conditional
probability bounds of Lemma~\ref{lem:rb-one-query} to the candidate
queries constructed in Lemma~\ref{lem:rb-candidate}.

\paragraph{What one query can reveal.}
For $t<0$, all realizations yield the same oracle reply at $(t,z)$.
For $t\ge0$, we use left-closed, right-open intervals and extend the
root's last gap to $[S-G,\infty)$.

Fix an internal node $j$ of duration $X$ and a stage $i\in[n]$.
Stage $i$ occupies $[a_j+t_i,T)$, where $T=a_j+t_{i+1}$ except that
$T=\infty$ for the last stage of the root. For a query $(t,z)$, we
define two nested hit events.
\begin{enumerate}[label=\textup{(\roman*)},align=left,widest=ii,leftmargin=0pt,
 itemindent=*,itemsep=4pt,parsep=0pt,topsep=4pt,
 before={\setlength{\abovedisplayskip}{7pt}\setlength{\belowdisplayskip}{7pt}}]
 \item \textbf{(Connection hit)} For the outgoing gap of child $i$, set
 \[
   \mathcal E_i^{\mathrm{conn}}
   :=\{a_j+t_i+D\le t<T\}\cap
   \bigl(\{Z(t,z)<A(t,z)\}\cup\{\|z-U_j-u_{i+1}\|\le 2W\}\bigr).
 \]
 On a miss in gap $i$, only $B_S$, the platforms on $\mathcal P_j$,
 and the one at $U_j+u_i$ can contribute.
 \item \textbf{(Stage hit)} For the entire stage, set
 \[
   \mathcal E_i^{\mathrm{stage}}
   :=\mathcal E_i^{\mathrm{conn}}\cup
   \{a_j+t_i\le t<T,\ \|z-U_j-u_i\|\le 2W\}.
 \]
 On a miss in stage $i$, only $B_S$ and the platforms on $\mathcal P_j$
 can contribute.
\end{enumerate}
For $t\le S$, both claims follow from Lemma~\ref{lem:rb-stage-geometry}
and~\eqref{rb:platforms}. For $t>S$, a miss implies $Z\ge A$, so the
oracle returns $\mathcal O_{B_S}(t,z)$ since $\Pi=0$.
Lemma~\ref{lem:rb-one-query} bounds the conditional probability of each
type of hit. See Appendix~\ref{app:proof-rb-one-query} for the proof.

\begin{restatable}[One-query bounds]{lemma}{oneQueryBounds}\label{lem:rb-one-query}
Fix an internal node $j$ of duration $X$ and a stage $i\in[n]$.
Let $\mathcal H$ be a $\sigma$-field such that $U_j$ and the query
$(t,z)$ are $\mathcal H$-measurable. The following bounds hold almost
surely for some $C_d>0$ depending only on $d$.
\begin{subequations}\label{rb:prob}
\begin{enumerate}[label=\textup{(\roman*)},align=left,widest=ii,leftmargin=0pt,itemindent=*,nosep]
\item \textup{\textbf{(Connection hit)}} If $u_i$ is $\mathcal H$-measurable
and $(V_i,u_{i+1})$ is independent of $\mathcal H$, then
\begin{equation}\label{rb:prob-conn}
 \Prob(\mathcal E_i^{\mathrm{conn}}\mid\mathcal H)
 \le C_d\left[
 \left(\frac{W}{R}\right)^{d-1}
 +\frac{w(X)}{R}\left(\frac{w(X)}{D^b}\right)^{d-2}
 \right].
\end{equation}
\item \textup{\textbf{(Stage hit)}} If $(u_i,V_i,u_{i+1})$ is independent
of $\mathcal H$, then
\begin{equation}\label{rb:prob-stage}
 \Prob(\mathcal E_i^{\mathrm{stage}}\mid\mathcal H)
 \le C_d\left(\frac{W}{R}\right)^{d-1}.
\end{equation}
\end{enumerate}
\end{subequations}
\end{restatable}

\begin{figure}[H]
\centering
\setlength{\abovecaptionskip}{5pt}
\scalebox{.89}{%
\begin{tikzpicture}[x=.78cm,y=1cm,font=\small,color=channelink,
    bracket/.style={channelaxis,line width=.46pt},
    bar/.style={fill=#1,draw=white,line width=.45pt},
    emptycell/.style={draw=channelgray,fill=white,line width=.45pt}]
 \foreach \a/\b/\lab in {1.2/7.4/1,7.4/13.6/2}{
   \draw[bracket] (\a+.05,4.20) -- ++(0,.12) -- (\b-.05,4.32)
     node[midway,fill=white,inner xsep=4pt,inner ysep=1pt,font=\footnotesize]
     {Stage $\lab$} -- ++(0,-.12);
 }
 \foreach \a/\b/\lab in {0/1.2/0,6.2/7.4/1,12.4/13.6/2}{
   \path[bar=channelprimary] (\a,3.60) rectangle (\b,4.04);
   \node[white,font=\scriptsize,inner sep=0pt] at ({(\a+\b)/2},3.82) {Gap $\lab$};
   \path[bar=channelprimary] (\a,3.025) rectangle (\b,3.405);
 }
 \foreach \a/\b/\lab in {1.2/6.2/{Child $1$ (node $j$)},7.4/12.4/{Child $2$}}{
   \draw[channelprimary,line width=.48pt] (\a,3.60) rectangle (\b,4.04);
   \node at ({(\a+\b)/2},3.82) {\lab};
   \foreach \s in {0,2.15,4.30}{
     \path[bar=channelsecondary] (\a+\s,3.025) rectangle (\a+\s+.7,3.405);
   }
 }
 \node[anchor=east,channelaxis,font=\footnotesize] at (-.24,3.82) {Root};
 \node[anchor=east,channelaxis,font=\footnotesize] at (-.24,3.215) {Gaps $\mathcal G$};
 \node[font=\footnotesize] at (3.70,3.215) {$e$};
 \def\leafstarts{1.9/1,4.05/2,8.10/3,10.25/4}
 \foreach \a/\k in \leafstarts {
   \path[bar=channelaccent] (\a,3.025) rectangle (\a+1.45,3.405);
   \node[font=\footnotesize,inner sep=0pt] at (\a+.725,3.215) {Leaf $\k$};
   \draw[channelgray!65,densely dashed,line width=.38pt]
     (\a,3.01)--(\a,2.80) (\a+1.45,3.01)--(\a+1.45,2.80);
 }
 \node[font=\footnotesize,channelaxis] at (14.96,3.215) {Progress};
 \newcommand{\scanrow}[4]{%
   \node[anchor=east,inner sep=0pt] at (-.24,#1) {#2};
   \node at (14.96,#1) {$#4$};
   \foreach \a/\k in \leafstarts {
     \ifnum\k>#3
       \path[emptycell] (\a,#1-.176) rectangle (\a+1.45,#1+.176);
       \ifnum\k=\numexpr#3+1\relax
         \filldraw[fill=channelaccent,draw=channelaccentline,line width=.55pt]
          (\a+.555,#1+.098)--(\a+.895,#1+.098)--(\a+.725,#1-.112)--cycle;
       \fi
     \else
       \fill[channelprimary] (\a,#1-.182) rectangle (\a+1.45,#1+.182);
     \fi
   }
 }
 \scanrow{2.55}{Before the scan}{0}{M_0=0}
 \draw[channelgray!60,line width=.42pt] (-3.45,2.15)--(16.13,2.15);
 \scanrow{1.70}{Future stage hit}{4}{M_1=4}
 \node at (.82,1.70) {$\mathcal E_2^{\mathrm{stage}}$};
 \scanrow{.99}{Connection hit}{2}{M_1=2}
 \node at (.82,.99) {$\mathcal E_1^{\mathrm{conn}}$};
 \scanrow{.28}{Ordinary query}{1}{M_1=1}
\end{tikzpicture}%
}
\caption{Three outcomes of the first scan for the partition in Figure~\ref{fig:time-tree}.
Both hits occur at the root. Dark cells mark counted leaves.
Each triangle marks the first uncounted leaf.}
\label{fig:one-query-bounds}
\end{figure}
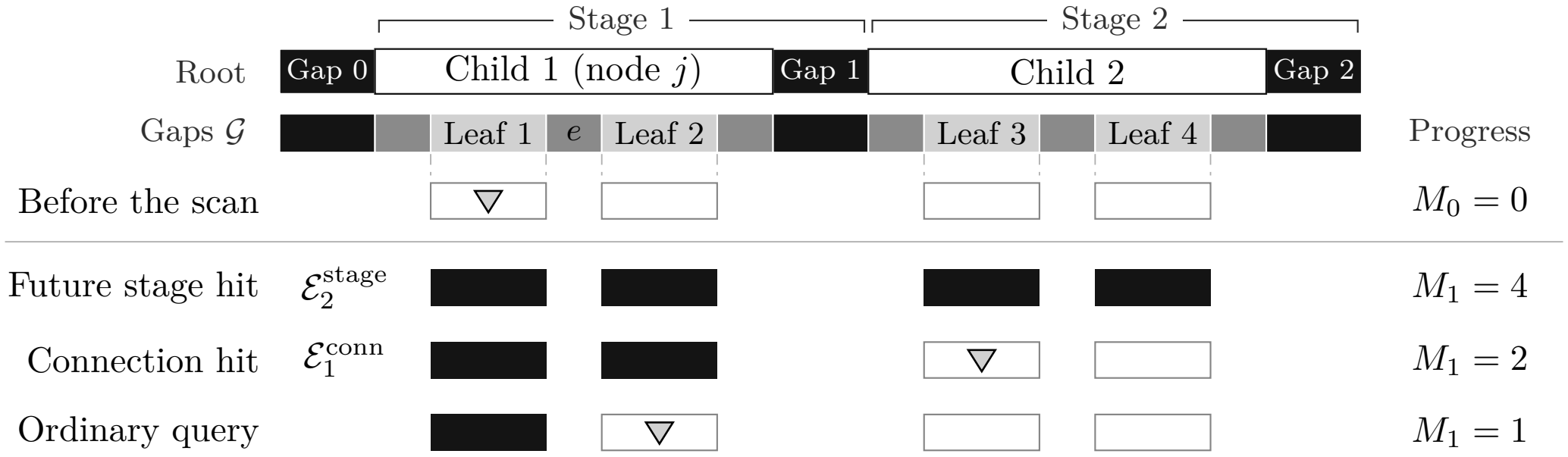

\paragraph{Counting progress under adaptive queries.}
An algorithm can choose $t>S$ on its first query without knowing the
exit $C(S)$. We therefore use the two hit events in
Lemma~\ref{lem:rb-one-query} to determine how many leaves each scan counts.
Figure~\ref{fig:one-query-bounds} illustrates the three possible outcomes
of the first scan.

\Needspace{10\baselineskip}
\begin{definition}[Progress]\label{def:rb-progress}
\samepage
Index the leaves chronologically and set $M_0=0$. Scan the queries in
order and the output last, stopping once $M_r=N$.

Scan $r$ of $(t,z)$ counts leaves $\ell,\ldots,M_r$, where the pointer
$\ell=M_{r-1}+1$ is hidden from the algorithm. Start at the root.
At each internal node $j$, let $i$ index the child containing $\ell$.
\begin{enumerate}[leftmargin=*,topsep=4pt,itemsep=2pt,parsep=0pt]
\item On $\mathcal E_k^{\mathrm{stage}}$ for some $k>i$, set $M_r$ to the last leaf index in $j$.
\item On $\mathcal E_i^{\mathrm{conn}}$, set $M_r$ to the last leaf index in child $i$.
\item Otherwise, descend to child $i$ if its interval contains $t$.
If not, or at a leaf, set $M_r=\ell$.
\end{enumerate}
Leaves counted under rule~1 or~2 are \emph{skipped}.
Let $M$ denote the final count.
\end{definition}

By Lemma~\ref{lem:rb-localization}, a successful output hits the well at
a time $t>S$ in the last gap of the root. Scanning such an output
therefore counts all remaining leaves by Definition~\ref{def:rb-progress}.
See Appendix~\ref{app:proof-rb-progress} for the proof of
Lemma~\ref{lem:rb-progress}.

\begin{restatable}[Progress required for success]{lemma}{progressForSuccess}\label{lem:rb-progress}
If an algorithm makes at most $q$ queries to $g_S$ and returns
$\widehat x$ with $\|\nabla g_S(\widehat x)\|\le\delta$, then $M=N$
and at least $N-q-1$ leaves are skipped.
\end{restatable}

To apply Lemma~\ref{lem:rb-progress}, we bound the expected number of
skipped leaves. Each skipped block is determined by its first leaf,
the node at which the scan stops, and the rule applied there.
For a leaf $\ell$ starting at $a_\ell$ and an ancestor $j$ of duration
$X$, define
\[
\begin{aligned}
\mathcal E_{\mathrm{f}}(\ell,j)
 &:=\{\exists r\colon M_{r-1}=\ell-1,\ \text{scan }r\text{ stops at }j\text{ by rule 1}\},\\
\mathcal E_{\mathrm{c}}(\ell,j)
 &:=\{\exists r\colon M_{r-1}=\ell-1,\ \text{scan }r\text{ stops at }j\text{ by rule 2}\}.
\end{aligned}
\]

Conditioning on the pointer reaching $\ell$ may invalidate the independence
assumptions of Lemma~\ref{lem:rb-one-query}.
Let $\mathcal F_\ell$ be the $\sigma$-field generated by the algorithm's
seed, the entrance draws of children starting by $a_\ell$, and the exit
draws of nodes ending by $a_\ell$. A \emph{candidate query} is an
$\mathcal F_\ell$-measurable point $Q_\ell$ used in scan $r$ whenever
$M_{r-1}=\ell-1$. We prove Lemma~\ref{lem:rb-candidate} in
Appendix~\ref{app:proof-rb-candidate}.

\begin{restatable}[Candidate queries]{lemma}{candidateQueries}
\postdisplaypenalty=10000
Every leaf $\ell$ admits a candidate query $Q_\ell$.\label{lem:rb-candidate}
For each ancestor $j$ of $\ell$, the following bounds hold almost surely:
\begin{subequations}\label{rb:candidate-bounds}
\begin{align}
 \Prob\bigl(\mathcal E_{\mathrm{f}}(\ell,j)\mid\mathcal F_\ell\bigr)
 &\le C_d\left(\frac{W}{R}\right)^{d-1},\label{rb:candidate-stage}\\
 \Prob\bigl(\mathcal E_{\mathrm{c}}(\ell,j)\mid\mathcal F_\ell\bigr)
 &\le C_d\left[
 \left(\frac{W}{R}\right)^{d-1}
 +\frac{w(X)}{R}\left(\frac{w(X)}{D^b}\right)^{d-2}
 \right],\label{rb:candidate-conn}
\end{align}
\end{subequations}
where $C_d$ is the constant in Lemma~\ref{lem:rb-one-query}.
\end{restatable}

\paragraph{Proof sketch of Theorem~\ref{thm:main}.}
A scan can skip many leaves, so we bound the probability that a fixed
leaf is skipped. At an ancestor of duration $X$, rule~1 can skip the
leaf from at most $X$ pointer positions. Rule~2 allows at most $D$
positions, all in the same child as the leaf.
Taking expectations in~\eqref{rb:candidate-stage}--\eqref{rb:candidate-conn}
and summing over these positions gives an $\mathcal{O}(X^{-\eta})$ bound
by~\eqref{rb:margins} of Lemma~\ref{lem:rb-scales}.
By Fact~\ref{fact:rb-leaf-count}, summing over the ancestors gives
$\mathcal{O}(S_0^{-\eta})$, which is at most $1/4$ for large $S_0$.

Thus at most $N/4$ leaves are skipped in expectation.
If a $q$-query algorithm achieves $\|\nabla g_S(\widehat x)\|\le\delta$
with probability at least $1/2$ on every instance, Lemma~\ref{lem:rb-progress}
implies $(N-q-1)/2\le N/4$. Hence $q=\Omega(N)=\Omega(S)$.

Set $S=(c_0\delta/\varepsilon)^\alpha$ and $f(x)=\frac{c_0}{S}g_S(w(S)x)$.
For small $c_0>0$, Lemma~\ref{lem:rb-regularity} gives
$f\in\mathcal F_{d,\beta}(1,1)$.
This rescaling preserves the query count and multiplies gradient norms
by $c_0S^{-1/\alpha}=\varepsilon/\delta$, giving $q=\Omega(\varepsilon^{-\alpha})$.
Since $\alpha$ is constant for $d\ge\lceil4+3/\beta\rceil$, adding unused
coordinates reduces the choice of uniform constants to finitely many
dimensions. See
Appendix~\ref{app:proof-thm-main} for the full proof.

\section{Conclusion and Future Works}
\label{sec:conclusion}

We have shown that gradient descent is optimal for finding an
$\varepsilon$-stationary point of a function with a Lipschitz gradient in every
dimension $d\ge 7$, even among randomized algorithms with access to both
function values and gradients.
More generally, for $\beta$-H\"older gradients, our lower bound matches the
gradient descent rate whenever the geometric exponent $(d-1)/3$ is at least
the smoothness exponent $1+1/\beta$.
Together with the upper bound from boundary trapping, this establishes
that the minimum dimension for gradient descent optimality is
$\Theta(1/\beta)$ as $\beta\downarrow 0$.

These bounds leave the exact critical dimension undetermined and raise
further questions about the roles of constraints, oracle access, and
higher-order smoothness.
\begin{itemize}[align=left,widest=iii,leftmargin=*,topsep=4pt,itemsep=4pt,parsep=0pt]
  \item \textbf{Critical dimension of the randomness barrier.}
  Gradient descent is optimal among deterministic gradient-only algorithms
  in every dimension~\citep{chewi2023,zhou2026}.
  Randomized trapping~\citep[Theorem~4.1]{zhou2026trapping} and
  Corollary~\ref{cor:lower-bound-general-parameters} yield
  \[
    \left\lceil 2+\frac{1}{\beta}\right\rceil
    \le d_1^\star(\beta)
    \le \left\lceil 4+\frac{3}{\beta}\right\rceil .
  \]
  For $\beta=1$, the remaining cases are $d\in\{3,4,5,6\}$.
  What is the smallest dimension $d_1^\star(\beta)$ in which gradient
  descent remains optimal when randomization is allowed?

  \item \textbf{Separation between constrained and unconstrained problems.}
  For $\beta=1$, \citet{hollender2023} established deterministic query
  complexities of $\Theta(\varepsilon^{-1/2})$ for finding an
  $\varepsilon$-KKT point on $[0,1]^2$ and $\Theta(\varepsilon^{-1})$
  for finding an $\varepsilon$-stationary point on $\R^2$.
  They note that the latter lower bound extends to randomized algorithms
  up to logarithmic factors~\citep[Remark~1]{hollender2025}.
  Their question for fixed $d\ge3$ concerns the query complexity of both
  problems~\citep[Section~1.2]{hollender2025}.
  For each fixed $d\ge7$, the $\widetilde{\mathcal{O}}(\varepsilon^{-2(d-1)/(d+1)})$
  upper bound on $[0,1]^d$~\citep{bubeck2024} and the $\Omega(\varepsilon^{-2})$
  lower bound on $\R^d$ in Theorem~\ref{thm:main} imply a polynomial separation.
  Does a polynomial separation also hold for randomized value-and-gradient
  queries in each dimension $3\le d\le6$?

  \item \textbf{Separation between gradient-only and value-and-gradient queries.}
  In dimension one, the deterministic and randomized gradient-only query
  complexities are $\Theta(\varepsilon^{-(1+1/\beta)})$ and
  $\Theta(\varepsilon^{-1})$, respectively. Access to function values
  reduces both to $\Theta(\log(1/\varepsilon))$~\citep{chewi2023,zhou2026}.
  For randomized algorithms, both oracles therefore permit an improvement
  over gradient descent in dimension one. Can access to function values
  strictly increase the critical dimension, so that
  $d_1^\star(\beta)<d_{0+1}^\star(\beta)$ for some $\beta\in(0,1]$?

  \item \textbf{Lower bounds under higher-order smoothness.}
  When $f$ has a Lipschitz Hessian, 
  gradient descent with variable stepsizes finds an $\varepsilon$-stationary point in $\mathcal{O}(\varepsilon^{-7/4})$ gradient evaluations~\citep{he2026gd,liu2026nacc},
  which matches the randomized first-order lower bound of $\Omega(\varepsilon^{-7/4})$ in high dimension~\citep{zhang2026hessian}.
  It is interesting to analysis the critical dimension of gradient descent under higher-order smoothness.

\end{itemize}

\paragraph{AI Usage.} We have been studying this problem since our earlier work on the adaptive complexity of finding a stationary point~\citep{zhou2025adaptive}, where we first attempted to construct a randomized ``riverbed'' hard function inspired by the construction of \citet{vavasis1993}. The lower bound presented in this paper was discovered and subsequently simplified through an iterative interaction between the authors and GPT. All statements and proofs were verified by the authors, who take full responsibility for the correctness of the results.

\clearpage
\bibliographystyle{plainnat}
\bibliography{references}

@article{carmon2020,
  author  = {Yair Carmon and John C. Duchi and Oliver Hinder and Aaron Sidford},
  title   = {Lower bounds for finding stationary points {I}},
  journal = {Mathematical Programming},
  volume  = {184},
  pages   = {71--120},
  year    = {2020},
  doi     = {10.1007/s10107-019-01406-y}
}

@article{bottou2018,
  author  = {L{\'e}on Bottou and Frank E. Curtis and Jorge Nocedal},
  title   = {Optimization Methods for Large-Scale Machine Learning},
  journal = {SIAM Review},
  volume  = {60},
  number  = {2},
  pages   = {223--311},
  year    = {2018}
}

@book{nemirovsky1983,
  author    = {Arkadi S. Nemirovsky and David B. Yudin},
  title     = {Problem Complexity and Method Efficiency in Optimization},
  publisher = {John Wiley \& Sons},
  year      = {1983}
}

@book{nesterov2018,
  author    = {Yurii Nesterov},
  title     = {Lectures on Convex Optimization},
  edition   = {2nd},
  series    = {Springer Optimization and Its Applications},
  publisher = {Springer},
  year      = {2018}
}

@article{yashtini2016,
  author  = {Maryam Yashtini},
  title   = {On the global convergence rate of the gradient descent method for functions with {H\"older} continuous gradients},
  journal = {Optimization Letters},
  volume  = {10},
  number  = {6},
  pages   = {1361--1370},
  year    = {2016}
}

@article{cartis2017,
  author  = {Coralia Cartis and Nicholas I. M. Gould and Philippe L. Toint},
  title   = {Worst-case evaluation complexity of regularization methods for smooth unconstrained optimization using {H\"older} continuous gradients},
  journal = {Optimization Methods and Software},
  volume  = {32},
  number  = {6},
  pages   = {1273--1298},
  year    = {2017}
}

@inproceedings{zhang2020,
  author    = {Jingzhao Zhang and Hongzhou Lin and Stefanie Jegelka and Suvrit Sra and Ali Jadbabaie},
  title     = {Complexity of Finding Stationary Points of Nonconvex Nonsmooth Functions},
  booktitle = {Proceedings of the 37th International Conference on Machine Learning},
  series    = {Proceedings of Machine Learning Research},
  volume    = {119},
  pages     = {11173--11182},
  publisher = {PMLR},
  year      = {2020}
}

@inproceedings{chewi2023,
  author    = {Sinho Chewi and S{\'e}bastien Bubeck and Adil Salim},
  title     = {On the complexity of finding stationary points of smooth functions in one dimension},
  booktitle = {Proceedings of the 34th International Conference on Algorithmic Learning Theory},
  series    = {Proceedings of Machine Learning Research},
  volume    = {201},
  pages     = {358--374},
  publisher = {PMLR},
  year      = {2023},
  url       = {https://proceedings.mlr.press/v201/chewi23a.html}
}

@misc{zhou2026,
  author = {Huanjian Zhou and Taiji Suzuki},
  title  = {On the Complexity of Finding Stationary Points of {$p$}-th Order {H{\"o}lder} Smooth Functions in One Dimension},
  year   = {2026},
  note   = {arXiv:2610.16295},
  url    = {https://arxiv.org/abs/2610.16295}
}

@inproceedings{zhou2025adaptive,
  author    = {Huanjian Zhou and Andi Han and Akiko Takeda and Masashi Sugiyama},
  title     = {The Adaptive Complexity of Finding a Stationary Point},
  booktitle = {Proceedings of the 38th Conference on Learning Theory},
  series    = {Proceedings of Machine Learning Research},
  volume    = {291},
  pages     = {6091--6123},
  publisher = {PMLR},
  year      = {2025},
  url       = {https://proceedings.mlr.press/v291/huanjian25a.html}
}

@misc{he2026gd,
  author = {Chang He and Xiaotian Jiang},
  title  = {Gradient Descent Achieves {$\mathcal{O}(\varepsilon^{-7/4})$} Convergence},
  month  = nov,
  year   = {2026},
  note   = {arXiv:2611.31917}
}

@misc{liu2026nacc,
  author = {Yin Liu and Ziyang Zeng and Junyu Zhang},
  title  = {Near Optimal Pure Stepsize Adaptation Acceleration for Gradient Descent on Nonconvex Optimization},
  month  = nov,
  year   = {2026},
  note   = {arXiv:2611.33931}
}

@misc{zhang2026hessian,
  author = {Haihan Zhang and Wendao Wu and Chenheng Zhang and Yanyi Li and Chunyuan Zheng and Cong Fang and Haoxuan Li and Zhouchen Lin},
  title  = {Matching Lower Bounds for Randomized First-Order Methods in {Hessian-Lipschitz} Nonconvex Optimization},
  year   = {2026},
  note   = {arXiv:2610.00245},
  url    = {https://arxiv.org/abs/2610.00245}
}

@inproceedings{bubeck2020,
  author    = {S{\'e}bastien Bubeck and Dan Mikulincer},
  title     = {How to Trap a Gradient Flow},
  booktitle = {Proceedings of the 33rd Conference on Learning Theory},
  series    = {Proceedings of Machine Learning Research},
  volume    = {125},
  pages     = {940--960},
  publisher = {PMLR},
  year      = {2020}
}

@article{bubeck2024,
  author  = {S{\'e}bastien Bubeck and Dan Mikulincer},
  title   = {How to Trap a Gradient Flow},
  journal = {SIAM Journal on Computing},
  volume  = {53},
  number  = {4},
  pages   = {803--824},
  year    = {2024},
  doi     = {10.1137/21M1397854}
}

@inproceedings{hollender2023,
  author    = {Alexandros Hollender and Emmanouil Zampetakis},
  title     = {The Computational Complexity of Finding Stationary Points in Non-Convex Optimization},
  booktitle = {Proceedings of the 36th Conference on Learning Theory},
  series    = {Proceedings of Machine Learning Research},
  volume    = {195},
  pages     = {5571--5572},
  publisher = {PMLR},
  year      = {2023}
}

@article{vavasis1993,
  author  = {Stephen A. Vavasis},
  title   = {Black-Box Complexity of Local Minimization},
  journal = {SIAM Journal on Optimization},
  volume  = {3},
  number  = {1},
  pages   = {60--80},
  year    = {1993}
}

@misc{wu2026tradeoffs,
  author = {Wendao Wu and Haihan Zhang and Chenheng Zhang and Yanyi Li and Chunyuan Zheng and Cong Fang and Haoxuan Li and Zhouchen Lin},
  title  = {Gradient-{Hessian} Query Tradeoffs: Matching Lower Bounds in Logarithmic Dimension},
  year   = {2026},
  note   = {arXiv:2610.22208},
  url    = {https://arxiv.org/abs/2610.22208}
}

@misc{zhou2026trapping,
  author = {Huanjian Zhou and Masashi Sugiyama and Taiji Suzuki},
  title  = {Finding Stationary Points under Higher-Order Smoothness: Trapping Algorithms and First-Order Lower Bounds},
  year   = {2026},
  note   = {arXiv:2610.02791},
  url    = {https://arxiv.org/abs/2610.02791}
}

@article{hollender2025,
  author  = {Alexandros Hollender and Manolis Zampetakis},
  title   = {The Computational Complexity of Finding Stationary Points in Non-Convex Optimization},
  journal = {Mathematical Programming},
  volume  = {213},
  number  = {1--2},
  pages   = {281--341},
  year    = {2025}
}

@article{benjamini1998,
  author  = {Itai Benjamini and Robin Pemantle and Yuval Peres},
  title   = {Unpredictable paths and percolation},
  journal = {The Annals of Probability},
  volume  = {26},
  number  = {3},
  pages   = {1198--1211},
  year    = {1998},
  doi     = {10.1214/aop/1022855749}
}

@misc{ding2026,
  author = {Yixi Ding and Ya-Xiang Yuan},
  title  = {Exponential Deterministic Query Complexity of {Goldstein} Stationarity},
  year   = {2026},
  note   = {arXiv:2609.38082},
  url    = {https://arxiv.org/abs/2609.38082}
}

@misc{kornowski2026,
  author = {Guy Kornowski},
  title  = {The Exponential Price of Determinism in Nonsmooth Nonconvex Optimization},
  year   = {2026},
  note   = {arXiv:2609.23837},
  url    = {https://arxiv.org/abs/2609.23837}
}

@inproceedings{davis2022,
  author    = {Damek Davis and Dmitriy Drusvyatskiy and Yin Tat Lee and Swati Padmanabhan and Guanghao Ye},
  title     = {A Gradient Sampling Method with Complexity Guarantees for {Lipschitz} Functions in High and Low Dimensions},
  booktitle = {Advances in Neural Information Processing Systems},
  volume    = {35},
  pages     = {6692--6703},
  year      = {2022}
}

@article{haggstrom1998,
  author  = {Olle H{\"a}ggstr{\"o}m and Elchanan Mossel},
  title   = {Nearest-neighbor walks with low predictability profile and percolation in {$2+\epsilon$} dimensions},
  journal = {The Annals of Probability},
  volume  = {26},
  number  = {3},
  pages   = {1212--1231},
  year    = {1998},
  doi     = {10.1214/aop/1022855750}
}

@article{ghadimi2019,
  author  = {Saeed Ghadimi and Guanghui Lan and Hongchao Zhang},
  title   = {Generalized Uniformly Optimal Methods for Nonlinear Programming},
  journal = {Journal of Scientific Computing},
  volume  = {79},
  number  = {3},
  pages   = {1854--1881},
  year    = {2019}
}

@inproceedings{kornowski2022small,
  author    = {Guy Kornowski and Ohad Shamir},
  title     = {On the Complexity of Finding Small Subgradients in Nonsmooth Optimization},
  booktitle = {OPT 2022: Optimization for Machine Learning (NeurIPS Workshop)},
  year      = {2022},
  note      = {arXiv:2209.10346},
  url       = {https://arxiv.org/abs/2209.10346}
}

@misc{nesterov2025,
  author = {Yurii Nesterov},
  title  = {Universal Complexity Bounds for Universal Gradient Methods in Nonlinear Optimization},
  year   = {2025},
  note   = {arXiv:2509.20902},
  url    = {https://arxiv.org/abs/2509.20902}
}

@inproceedings{tian2022,
  author    = {Lai Tian and Kaiwen Zhou and Anthony Man-Cho So},
  title     = {On the Finite-Time Complexity and Practical Computation of Approximate Stationarity Concepts of {Lipschitz} Functions},
  booktitle = {Proceedings of the 39th International Conference on Machine Learning},
  series    = {Proceedings of Machine Learning Research},
  volume    = {162},
  pages     = {21360--21379},
  publisher = {PMLR},
  year      = {2022},
  url       = {https://proceedings.mlr.press/v162/tian22a.html}
}

@inproceedings{zhangli2023quantum,
  author    = {Chenyi Zhang and Tongyang Li},
  title     = {Quantum Lower Bounds for Finding Stationary Points of Nonconvex Functions},
  booktitle = {Proceedings of the 40th International Conference on Machine Learning},
  series    = {Proceedings of Machine Learning Research},
  volume    = {202},
  pages     = {41268--41299},
  publisher = {PMLR},
  year      = {2023},
  url       = {https://proceedings.mlr.press/v202/zhang23u.html}
}

\appendix

\section{Proof of Lemma~\ref{lmm:normal}}
\label{app:proof-normal}

\noindent\textbf{Lemma~\ref{lmm:normal} (Restated).}
{\itshape
For every $L,\Delta,\varepsilon>0$,
\[
\mathcal C_{d,\beta}(\varepsilon,L,\Delta)
= \mathcal C_{d,\beta}\Bigl(\frac{\varepsilon}{L^{\frac{1}{1+\beta}}\Delta^{\frac{\beta}{1+\beta}}},1,1\Bigr).
\]
}

\begin{proof}[Proof of Lemma~\ref{lmm:normal}]
For $f\in\mathcal F_{d,\beta}(L,\Delta)$, set
\[
 s:=\left(\frac{\Delta}{L}\right)^{\frac{1}{1+\beta}},
 \qquad
 g(z):=\frac{f(sz)}{\Delta}.
\]
Since $g_\star=f_\star/\Delta$ and $\nabla g(z)=\frac{s}{\Delta}\nabla f(sz)$, we have
\[
 g(0)-g_\star=\frac{f(0)-f_\star}{\Delta}\le 1,
 \qquad
 [\nabla g]_\beta
 =\frac{s^{1+\beta}}{\Delta}[\nabla f]_\beta
 =\frac{[\nabla f]_\beta}{L}\le 1.
\]
Thus $f\mapsto g$ is a bijection from $\mathcal F_{d,\beta}(L,\Delta)$
onto $\mathcal F_{d,\beta}(1,1)$ with inverse $f(x)=\Delta g(x/s)$.

The oracle replies $\mathcal O_f(sz)$ and $\mathcal O_g(z)$ determine
each other. For any output $z$,
\[
 \|\nabla f(sz)\|<\varepsilon
 \quad\Longleftrightarrow\quad
 \|\nabla g(z)\|<\frac{s\varepsilon}{\Delta}
 =\frac{\varepsilon}{L^{\frac{1}{1+\beta}}\Delta^{\frac{\beta}{1+\beta}}}.
\]
Thus rescaling queries and outputs preserves both the query count and
the success probability.
\end{proof}

\section{Geometric Properties of the Construction}
\label{app:rb-geometry}

We first count the leaves of the time partition in Section~\ref{sec:rb-recursive}.
We then use the geometry of the center curve and the platforms to bound
the width of the well and the first two derivatives of $A$ and $Z$.
All estimates hold uniformly over the realizations for $S\ge S_0$, where $S_0$ is sufficiently large
depending only on $d\ge7$ and $\beta\in(0,1]$.

\subsection{Scales and the Time Partition}
\label{app:proof-rb-scales}

For a node $j$ of duration $X=S_j$, write $I_j=[a_j,a_j+X]$. Recall that
\[
 \alpha=\min\left\{\frac{d-1}{3},\frac{1+\beta}{\beta}\right\},\qquad
 b=1-\frac{3}{3d-7},\qquad \eta=\frac{1}{(3d-7)^3}.
\]
The child duration, scale parameter, platform width, and smoothing scale are
\[
 D=X^{b+\eta},\qquad R=X^b,\qquad W=20D^b,\qquad w(X)=X^{1-\frac1\alpha}.
\]
The following comparisons hold at every level of the partition.

\scaleEstimates*

\begin{proof}[Proof of Lemma~\ref{lem:rb-scales}]
Since $2\le\alpha\le\frac{d-1}{3}$ and $0<b<b+\eta<1$, we have
\[
 \frac{D}{X}=X^{-(1-b-\eta)},\qquad
 \frac{R}{D}=X^{-\eta},\qquad
 \frac{W}{R}=20\left(\frac{D}{X}\right)^b,\qquad
 \frac{w(D)}{w(X)}=\left(\frac{D}{X}\right)^{1-\frac{1}{\alpha}}.
\]
Each ratio tends to zero as $X\to\infty$.

To compare $w(X)$ with $W$, we use $w(D)\le w(X)$, $W=20D^b$,
and $D\ge X^b$ to obtain
\[
 \frac{w(X)}{W}\le\frac{w(X)^2}{Ww(D)}
 =\frac{X^{2(1-\frac{1}{\alpha})}}{20D^{b+1-\frac{1}{\alpha}}}
 \le\frac{1}{20}X^{(2-b)(1-\frac{1}{\alpha})-b^2}.
\]
Since $\alpha\le\frac{d-1}{3}$ and $2-b>0$, the exponent satisfies
\[
 (2-b)\left(1-\frac{1}{\alpha}\right)-b^2
 \le (2-b)\frac{d-4}{d-1}-b^2
 =-\frac{12}{(d-1)(3d-7)^2}<0.
\]
Both ratios therefore tend to zero.

We next prove $\frac{w(D)}{D^b}\le\frac{D^b}{R}$.
Since $R<D$, it suffices to show that $\frac{w(D)}{D^b}\le D^{b-1}$.
As $D>1$, this is equivalent to $1-\frac{1}{\alpha}-b\le b-1$.
The difference between the two exponents is
\[
 (b-1)-\left(1-\frac{1}{\alpha}-b\right)
 =\frac{1}{\alpha}-2(1-b)
 \ge\frac{3}{d-1}-\frac{6}{3d-7}
 =\frac{3(d-5)}{(d-1)(3d-7)}>0.
\]
Hence
\[
 \frac{w(D)}{D^b}=D^{1-\frac{1}{\alpha}-b}
 \le D^{b-1}=\frac{D^b}{D}\le\frac{D^b}{R}.
\]

To prove~\eqref{rb:margins}, we show that the exponent of $X$
in each term is at most $-\eta$.
For the first term, $\frac{W}{R}=20\bigl(\frac{D}{X}\bigr)^b$ gives
\[
 X\left(\frac{W}{R}\right)^{d-1}
 =20^{d-1}X^{1-(d-1)b(1-b-\eta)}.
\]
Since $(3d-19)(3d-7)\ge d$ for $d\ge7$ and $b<1$, we have
\begin{align*}
 1-(d-1)b(1-b-\eta)
 &= -\frac{3d-19}{(3d-7)^2}+(d-1)b\eta\\
 &= \bigl((d-1)b-(3d-19)(3d-7)\bigr)\eta<-\eta.
\end{align*}

For the second term, $\frac{D}{R}=X^\eta$ gives
\[
 D\frac{w(X)}{R}\left(\frac{w(X)}{D^b}\right)^{d-2}
 =X^{\eta+(d-1)(1-\frac{1}{\alpha})-(d-2)b(b+\eta)}.
\]
Using $1-\frac{1}{\alpha}\le\frac{d-4}{d-1}$ and $(d-2)b\ge1$, we obtain
\begin{align*}
 \eta+(d-1)\left(1-\frac{1}{\alpha}\right)-(d-2)b(b+\eta)
 &\le d-4-(d-2)b^2+\bigl(1-(d-2)b\bigr)\eta\\
 &\le d-4-(d-2)b^2
 =-\frac{3d-4}{(3d-7)^2}<-\eta.
\end{align*}
Thus the sum in~\eqref{rb:margins} is at most $(20^{d-1}+1)X^{-\eta}$.
\end{proof}

By Lemma~\ref{lem:rb-scales}, we may fix $S_0$ so that, for all $X\ge S_0$,
\[
 w(D)\le w(X)\le D^b=\frac{W}{20},\qquad
 3W<R,\qquad 16R\le D,\qquad D+16R\le X.
\]
Each internal node begins with a gap of length $G$, followed by $n$
stages of length $D+G$. We bound the time available for each connection.

\Needspace{8\baselineskip}
\begin{fact}[Gap lengths]\label{fact:rb-gaps}
Every gap has length $G\ge8R$. At an internal node with $n$ children,
\[
 G<16R+\frac{D}{n+1}<2D.
\]
\end{fact}

\begin{proof}[Proof of Fact~\ref{fact:rb-gaps}]
At a leaf, $G=X\ge8R$. Otherwise, $n=\left\lfloor\frac{X}{D+16R}\right\rfloor\ge1$, so
\[
 16nR\le X-nD<D+16(n+1)R.
\]
Dividing by $n+1$ gives the bounds since $G=(X-nD)/(n+1)$,
$\frac{n}{n+1}\ge\frac12$, and $16R\le D$.
\end{proof}

The partition depends only on a node's duration. Thus all nodes at
level $r$ have the same duration $X_r$, and all $N$ leaves lie at a
common level $h$. Since $D+16R\le X$, a node is a leaf precisely when
$D<S_0$. Hence
\[
 X_0=S,\qquad X_{r+1}=X_r^{b+\eta}\quad (0\le r<h),\qquad
 S_0\le X_h<S_0^{\frac{1}{b+\eta}}.
\]
\Needspace{9\baselineskip}
To count the leaves, we show that their intervals cover at least half of $[0,S]$.

\begin{fact}[Number of leaves]\label{fact:rb-leaf-count}
The level durations and the number of leaves satisfy
\[
 \sum_{r<h}X_r^{-\eta}\le2S_0^{-\eta},\qquad
 \frac{S}{2S_0^{\frac{1}{b+\eta}}}\le N\le\frac{S}{S_0}.
\]
\end{fact}

\begin{proof}[Proof of Fact~\ref{fact:rb-leaf-count}]
Since $1-b-\eta=\frac{3}{3d-7}-\eta\ge\eta$, for $r<h$ we have
\[
 \frac{X_r^{-\eta}}{X_{r+1}^{-\eta}}
 =X_r^{-\eta(1-b-\eta)}\le S_0^{-\eta^2}\le\frac12.
\]
Summing from the leaves toward the root gives
\[
 \sum_{r<h}X_r^{-\eta}\le X_h^{-\eta}\sum_{m=0}^{h}2^{-m}
 \le 2X_h^{-\eta}\le2S_0^{-\eta}.
\]

At an internal node of duration $X$, the $n$ children each have duration
$D$. Since $n\ge\frac{X}{D+16R}-1$, the fraction occupied by gaps is
\[
 1-\frac{nD}{X}
 \le\frac{16R}{D+16R}+\frac{D}{X}
 \le16X^{-\eta}+X^{-(1-b-\eta)}\le17X^{-\eta}.
\]
The intervals at level $r$ have disjoint interiors and total length
at most $S$. Their gaps therefore have total length at most
$17SX_r^{-\eta}$ for $r<h$. Subtracting these gaps from $[0,S]$
leaves the $N$ leaf intervals, so
\begin{equation}\label{rb:leaf-mass}
 \frac{NX_h}{S}
 \ge 1-17\sum_{r<h}X_r^{-\eta}
 \ge 1-34S_0^{-\eta}\ge\frac12.
\end{equation}
Combining~\eqref{rb:leaf-mass} with $NX_h\le S$ and the bounds on $X_h$
yields
\[
 \frac{S}{2S_0^{\frac{1}{b+\eta}}}\le\frac{S}{2X_h}\le N
 \le\frac{S}{X_h}\le\frac{S}{S_0}.\qedhere
\]
\end{proof}

\Needspace{11\baselineskip}
\subsection{Entrances and Exits}
\label{app:rb-entrances}

Fix a node $j$ with entrance $U_j=C(a_j)$ and $n$ children. Relative to $U_j$,
the child entrances are $u_1,\ldots,u_n$ and the exit of $j$ is
$u_{n+1}$. Child $i$ exits at $v_i=u_i+V_i$. Set $v_0=0$.
The displacement across gap $e=(j,i)$ is $y_e=u_{i+1}-v_i$.
The alternating signs of the first coordinates allow us to control
$\|y_e\|$ by $L_e=|(y_e)_1|$.

\begin{fact}[Separation of entrances and direction of motion]\label{fact:rb-endpoints}
For $1\le i\le n+1$, $\|u_i\|\le3R$. For $1\le i\le n$,
\[
 \|V_i\|\le3D^b,\qquad |(u_{i+1}-u_i)_1|\ge2R.
\]
On every gap $e=(j,i)$, including the initial gap,
\[
 (y_e)_1=(-1)^{n-i}L_e,\qquad R\le L_e\le5R,\qquad \|y_e\|\le7R.
\]
\end{fact}

\begin{proof}[Proof of Fact~\ref{fact:rb-endpoints}]
By~\eqref{rb:entrances} and~\eqref{rb:child-exits},
\[
 \begin{aligned}
 (-1)^{n+1-i}u_i&\in[R,2R]\times B_{d-2}(0,R) &&(1\le i\le n+1),\\
 V_i&\in[D^b,2D^b]\times B_{d-2}(0,D^b) &&(1\le i\le n).
 \end{aligned}
\]
Hence $\|u_i\|\le\sqrt5 R$,
$\|V_i\|\le\sqrt5 D^b$, and consecutive first coordinates have
opposite signs and absolute value at least $R$.

For $i=0$, we have $y_e=u_1$ and $R\le(-1)^n(y_e)_1\le2R$.
For $i\ge1$, subtracting $V_i$ from $u_{i+1}-u_i$ changes its first
coordinate by at most $2D^b$. Since $D^b=W/20<R/60$,
\[
 R<2R-2D^b\le(-1)^{n-i}(y_e)_1\le4R+2D^b<5R.
\]
Also, $\|y_e\|\le\|u_{i+1}\|+\|u_i\|+\|V_i\|\le6R+3D^b<7R$.
\end{proof}

\Needspace{13\baselineskip}
\subsection{The Center Curve}
\label{app:rb-curve}

We verify that the curve $C(t)=\sum_{e\in\mathcal G}\frac{\theta_e(t)}{L_e}y_e$
in~\eqref{rb:center} interpolates the prescribed entrances and exits at every level.
Here $\mathcal G$ is the set of all gaps. At node $j$, the times
$t_i=iG+(i-1)D$ mark the child entrances for $1\le i\le n$ and
the exit at $t_{n+1}=X$.

\begin{fact}[Motion of the center]\label{fact:rb-motion}
At every node $j$,
\[
 C(a_j+t_i)=U_j+u_i,\qquad 1\le i\le n+1.
\]
For each gap $e=(j,i)$ with end time $T_e=a_j+t_{i+1}$,
\[
 C(t)=U_j+v_i+\frac{\theta_e(t)}{L_e}y_e,\qquad T_e-G\le t\le T_e.
\]
In particular, $C(t)=U_j+u_{i+1}$ on $[T_e-2W,T_e]$.
\end{fact}

\begin{proof}[Proof of Fact~\ref{fact:rb-motion}]
Facts~\ref{fact:rb-gaps} and~\ref{fact:rb-endpoints} give
$w(X)<L_e$ and $L_e+2W<6R<G$. Recall that $p_X(x)=x_+$ outside
$(0,w(X))$ and $0\le p_X(x)\le x_+$. It follows that
\[
 \theta_e(t)=p_X\bigl(L_e-p_X(T_e-t-2W)\bigr)\in[0,L_e],\qquad
 \theta_e(t)=
 \begin{cases}
  0,& t\le T_e-G,\\
  L_e,& t\ge T_e-2W.
 \end{cases}
\]
Indeed, the inner term $p_X(T_e-t-2W)$ exceeds $L_e$ in the first
case and vanishes in the second. Since the gaps have disjoint interiors,
only the summand indexed by $e$ can vary on this gap. Thus
\[
 C(t)-C(T_e-G)=\frac{\theta_e(t)}{L_e}y_e,\qquad
 C(T_e)-C(T_e-G)=y_e.
\]

We now argue by induction from the leaves. At a leaf the only
displacement is $y_{(j,0)}=u_1$. At an internal node, the induction
hypothesis gives displacement $V_r$ across child $r$. Adding the
initial displacement and the displacements of the first $i-1$ stages,
we obtain
\[
 \begin{aligned}
 C(a_j+t_i)-U_j
 &=u_1+\sum_{r=1}^{i-1}\bigl(V_r+u_{r+1}-v_r\bigr)\\
 &=u_1+\sum_{r=1}^{i-1}(u_{r+1}-u_r)=u_i.
 \end{aligned}
\]
Taking $i=n+1$ gives the displacement across $j$, completing the
induction. The initial gap starts at $U_j$, and gap $i\ge1$ starts at
$U_j+u_i+V_i=U_j+v_i$. The formula on each gap follows.
\end{proof}

\Needspace{9\baselineskip}
The next bound controls the distance from the entrance of a node
throughout its interval, including the time spent in its descendants.

\begin{fact}[Distance from the entrance]\label{fact:rb-center-range}
For every node $j$ of duration $X$,
\[
 \sup_{t\in I_j}\|C(t)-U_j\|\le4R.
\]
\end{fact}

\begin{proof}[Proof of Fact~\ref{fact:rb-center-range}]
On a gap of $j$, Fact~\ref{fact:rb-motion} expresses $C(t)-U_j$ as
a convex combination of $v_i$ and $u_{i+1}$. Both norms are at most
$3R+3D^b<4R$ by Fact~\ref{fact:rb-endpoints}. This proves the claim at
every leaf. If $t$ lies in child $k$ of index $i$, the induction
hypothesis at $k$ and the identity $U_k=U_j+u_i$ give
\[
 \|C(t)-U_j\|\le\|C(t)-U_k\|+\|u_i\|\le4D^b+3R<4R.\qedhere
\]
\end{proof}

\Needspace{9\baselineskip}
The parametrization by the first coordinate keeps the speed bounded
independently of $X$. The scale $w(X)$ controls the acceleration.

\begin{fact}[Velocity and acceleration]\label{fact:rb-center-derivatives}
The curve $C$ is $C^2$. On every gap of a node of duration $X$,
\[
 \|C'(t)\|\le63,\qquad \|C''(t)\|\lesssim\frac{1}{w(X)}.
\]
\end{fact}

\begin{proof}[Proof of Fact~\ref{fact:rb-center-derivatives}]
For $Y>0$, write $p_Y(x)=x\,s(\xi)$ with $\xi=\frac{x}{w(Y)}$. The cutoff
$s$ is $C^2$, with $s'(\xi)=30\xi^2(1-\xi)^2\le\frac{15}{8}$ on $[0,1]$
and $s'=s''=0$ outside this interval. Hence
\[
 0\le p_Y'(x)=s(\xi)+\xi s'(\xi)\le3,\qquad
 |p_Y''(x)|=\frac{|2s'(\xi)+\xi s''(\xi)|}{w(Y)}
 \lesssim\frac{1}{w(Y)}.
\]
The defining sum for $C$ is finite and each summand is $C^2$.
By the chain rule,
\[
 |\theta_e'|\le\|p_X'\|_\infty^2\le9,\qquad
 |\theta_e''|\le
 \bigl(\|p_X'\|_\infty^2+\|p_X'\|_\infty\bigr)\|p_X''\|_\infty
 \lesssim\frac{1}{w(X)}.
\]
The claim follows from Fact~\ref{fact:rb-motion} and
$\frac{\|y_e\|}{L_e}\le7$ in Fact~\ref{fact:rb-endpoints}.
\end{proof}

\Needspace{14\baselineskip}
\subsection{The Platforms and Local Depth}
\label{app:rb-platforms}

Write $\Pi_r$ for the summand of~\eqref{rb:platforms} indexed by $r$. For each node
$j$, let $\mathcal P_j$ consist of the nonroot nodes on the path from
the root to $j$, and let $\mathcal D_j$ be the set of strict descendants
of $j$. We first locate the nonzero platforms in time and space.

\begin{fact}[Support of the platforms]\label{fact:rb-platforms}
For every child $k$ of $j$,
\[
 \Pi_k(t,z)\ne0\quad\Longrightarrow\quad
 t\in(a_k-2W,b_k)\subseteq I_j^\circ,\qquad \|z-U_k\|<2W.
\]
For every nonroot node $r$ with $\Pi_r(t,z)\ne0$,
\[
 t\in I_j\ \Longrightarrow\ r\in\mathcal P_j\cup\mathcal D_j,\qquad
 r\in\mathcal D_j\ \Longrightarrow\ \|z-U_j\|<4R.
\]
\end{fact}

\begin{proof}[Proof of Fact~\ref{fact:rb-platforms}]
Let $k$ be child $i$ of $j$. Its height is $P_k=X+2t_i-D>0$,
its width is $W$, and its outgoing gap ends at $b_k=a_k+D+G$.
Since $s(u)>0$ precisely when $u>0$,
\[
 \begin{aligned}
 \Pi_k(t,z)
 &=P_k\,s\left(\frac{b_k-t}{W}\right)
       s\left(2-\frac{d_D(z-U_k)+p_D(a_k-t)}{W}\right),\\
 \Pi_k(t,z)>0
 &\quad\Longleftrightarrow\quad
 t<b_k\quad\text{and}\quad d_D(z-U_k)+p_D(a_k-t)<2W.
 \end{aligned}
\]
If $t\le a_k-2W$, then $p_D(a_k-t)=a_k-t\ge2W$ since $w(D)<2W$.
Also, $p_D\ge0$ and $d_D(z-U_k)\ge\|z-U_k\|$. This proves the
time and distance bounds. By Fact~\ref{fact:rb-gaps}, $G>2W$, so
$(a_k-2W,b_k)$ lies in $I_j^\circ$ and meets no sibling interval.

Suppose $t\in I_j$ and $r\notin\mathcal P_j\cup\mathcal D_j$.
At the first divergence of the two paths from the root, let $p$ and
$q$ be the siblings on the paths to $j$ and $r$, respectively.
If $r=q$, its platform vanishes on $I_p\supseteq I_j$. If $r$ is a
strict descendant of $q$, its platform can be nonzero only in
$I_q^\circ$, which is disjoint from $I_p$.

Finally, suppose $r\in\mathcal D_j$ and let $k$ be the child of $j$
on the path to $r$. Since $a_r\in I_k$, Fact~\ref{fact:rb-center-range}
gives $\|U_r-U_k\|\le4D^b$. Also $W_r=20S_r^b\le W$.
If $\Pi_r(t,z)\ne0$, the spatial bound just proved and
Facts~\ref{fact:rb-endpoints} and~\ref{fact:rb-motion} yield
\[
 \|z-U_j\|\le\|z-U_r\|+\|U_r-U_k\|+\|U_k-U_j\|
 <2W+4D^b+3R<4R,
\]
where $D^b=W/20$ and $3W<R$.
\end{proof}

\Needspace{14\baselineskip}
We next identify which platforms can contribute in addition to those
on $\mathcal P_j$. For a gap $e$ of $j$, let $\mathcal I_e$ be the set
of children of $j$ adjacent to $e$.

\begin{fact}[Platform contributions]\label{fact:rb-platform-contributions}
If $t\in I_k$ for a child $k$ of $j$ and $d_D(z-U_k)>W$, then
\[
 \Pi(t,z)=\sum_{r\in\mathcal P_j}\Pi_r(t,z)+\Pi_k(t,z).
\]
If $t$ lies in a gap $e$ of $j$, then
\[
 \Pi(t,z)=\sum_{r\in\mathcal P_j}\Pi_r(t,z)
          +\sum_{k\in\mathcal I_e}\Pi_k(t,z),
\]
and at most one term in the second sum is nonzero.
\end{fact}

\begin{proof}[Proof of Fact~\ref{fact:rb-platform-contributions}]
For $t\in I_k$, Fact~\ref{fact:rb-platforms} allows only platforms in
$\mathcal P_k\cup\mathcal D_k$. If a strict descendant of $k$ contributes,
the same fact at $k$ gives
\[
 d_D(z-U_k)\le w(D)+\|z-U_k\|\le w(D)+4D^b\le5D^b<W.
\]
The first assertion now follows from $\mathcal P_k=\mathcal P_j\cup\{k\}$.

A gap of $j$ misses the interior of each child interval. Thus all
platforms strictly below a child vanish, even at the endpoints of the
gap. By Fact~\ref{fact:rb-platforms}, a child's platform can contribute
only during its own interval or one of the two adjacent gaps.
If two children flank $e$, their entrances are at least $2R>4W$
apart by Fact~\ref{fact:rb-endpoints}. Their balls of radius $2W$ are
disjoint.
\end{proof}

\Needspace{4\baselineskip}
To determine the local depth at $(t,z)$ with $t\in[0,S]$, start at the
root. At each node descend into child $k$ if $t\in I_k$ and
$d_D(z-U_k)\le W$, using that node's scales. At the stopping node
$j$, set $X=S_j$ and $\tau=t-a_j$.

\Needspace{7\baselineskip}
\begin{fact}[Local depth]\label{fact:rb-depth}
For $t\in[0,S]$, let $j$ be the stopping node for $(t,z)$.
Every platform on $\mathcal P_j$ is at full height at $(t,z)$.
At most one other platform is nonzero, and it belongs to
a child of $j$. Moreover,
\[
 \frac{D}{2}\le A(t,z)\le X+2\tau\le3X.
\]
Throughout $\R^d$, $1\le A(t,z)\le4S$.
\end{fact}

\begin{proof}[Proof of Fact~\ref{fact:rb-depth}]
For each $r\in\mathcal P_j$, the descent rule gives $t\in I_r$ and
$d_{S_r}(z-U_r)\le W_r$. Both cutoffs equal one, so $\Pi_r=P_r$.
By~\eqref{rb:telescope},
\[
 S+2t-\sum_{r\in\mathcal P_j}P_r=S_j+2(t-a_j)=X+2\tau.
\]
At the stopping node, $t$ lies in a gap or in a child interval whose
plateau does not contain $(t,z)$. Fact~\ref{fact:rb-platform-contributions}
leaves at most one additional platform. Since $A=S+2t-\Pi$ on
$[0,S]$, we get $A=X+2\tau$ if no such platform contributes.
Otherwise, let $k$ be the contributing child of index $i$.
Fact~\ref{fact:rb-platforms} gives $\tau>t_i-2W$, whence
\[
 X+2\tau\ge A=X+2\tau-\Pi_k
 \ge X+2\tau-P_k=D+2(\tau-t_i)>D-4W\ge\frac D2.
\]

Outside $[0,S]$ all platforms vanish. Using $0\le x_+-p_S(x)\le w(S)$
in~\eqref{rb:depth} gives
\[
 \begin{aligned}
 S-2w(S)&\le A=S-2\bigl(-t-p_S(-t)\bigr)\le S &&(t<0),\\
 3S&\le A=3S+2\bigl(t-S-p_S(t-S)\bigr)\le3S+2w(S) &&(t>S).
 \end{aligned}
\]
Since $D\ge S_0^{b+\eta}$ and $w(S)=o(S)$, the global bounds follow.
\end{proof}

\Needspace{13\baselineskip}
A platform can have height of order $X$ where the local depth is
only of order $D$. The comparison $w(X)^2=o(Ww(D))$ in
Lemma~\ref{lem:rb-scales} controls the derivatives across these two scales.

\begin{fact}[Derivatives of the platforms and local depth]\label{fact:rb-depth-derivatives}
As $S_0\to\infty$, uniformly over $(t,z)\in\R^d$ and $S\ge S_0$,
\begin{equation}\label{eq:app3-platform}
 \|\nabla\Pi\|=o\bigl(A^{\frac{1}{\alpha}}\bigr),\qquad
 \|\nabla^2\Pi\|=o\bigl(A^{\frac{2}{\alpha}-1}\bigr).
\end{equation}
Consequently,
\[
 \|\nabla A\|\lesssim A^{\frac{1}{\alpha}},\qquad
 \|\nabla^2 A\|\lesssim A^{\frac{2}{\alpha}-1}.
\]
\end{fact}

\begin{proof}[Proof of Fact~\ref{fact:rb-depth-derivatives}]
Since $s'=s''=0$ wherever $s\in\{0,1\}$, platforms at zero or full
height have zero gradient and Hessian. For $t\in[0,S]$,
Fact~\ref{fact:rb-depth} leaves at most one platform to differentiate,
of height at most $3X$.

For $Y>0$, the function $d_Y(z)=(w(Y)^2+\|z\|^2)^{1/2}$ satisfies
\[
 \nabla d_Y(z)=\frac{z}{d_Y(z)},\qquad
 \nabla^2d_Y(z)=\frac{I}{d_Y(z)}-\frac{zz^\top}{d_Y(z)^3}.
\]
Thus $\|\nabla d_Y\|\le1$ and $\|\nabla^2d_Y\|\le1/d_Y\le1/w(Y)$.
Using also the bounds on $p_D$ from the proof of
Fact~\ref{fact:rb-center-derivatives}, we obtain for either cutoff argument $\phi$
\[
 \|\nabla\phi\|\lesssim\frac1W,\qquad
 \|\nabla^2\phi\|\lesssim\frac{1}{Ww(D)},\qquad
 \|\nabla^2(s\circ\phi)\|\lesssim\frac{1}{W^2}+\frac{1}{Ww(D)}.
\]
By the product rule and $w(D)\le W$,
\[
 \|\nabla\Pi\|\lesssim\frac{X}{W},\qquad
 \|\nabla^2\Pi\|\lesssim\frac{X}{Ww(D)}.
\]
Since $A\le3X$ and $\alpha\ge2$, we have
$X^{\frac{2}{\alpha}-1}\lesssim A^{\frac{2}{\alpha}-1}$. Hence
\[
 \frac{X}{Ww(D)}=
 \frac{w(X)^2}{Ww(D)}X^{\frac{2}{\alpha}-1}
 =o\bigl(A^{\frac{2}{\alpha}-1}\bigr).
\]
Multiplying by $w(D)\le w(2A)$ yields
$X/W=o(A^{1/\alpha})$, proving~\eqref{eq:app3-platform} on $[0,S]$.

For $t\notin[0,S]$, $\Pi$ vanishes identically. The remaining terms in
$A=S+2t+2p_S(-t)-2p_S(t-S)-\Pi$ have bounded gradients and Hessians
of order $1/w(S)$. By $1\le A\le4S$,
\[
 \|\nabla A\|\lesssim1+\|\nabla\Pi\|\lesssim A^{\frac{1}{\alpha}},\qquad
 \|\nabla^2A\|\lesssim\frac1{w(S)}+\|\nabla^2\Pi\|
 \lesssim A^{\frac{2}{\alpha}-1},
\]
where $1/w(S)\le S^{\frac{2}{\alpha}-1}\lesssim A^{\frac{2}{\alpha}-1}$.
\end{proof}

\Needspace{14\baselineskip}
\subsection{The Channel Well}
\label{app:rb-well}

Recall that $Z(t,z)=w^{-1}(d_1(z-C(t)))$. The well is active precisely
when $Z<A$, or equivalently when $d_1(z-C(t))<w(A)$. We first relate
its width to the duration of any node containing $t$.

\begin{fact}[Localization of the well]\label{fact:rb-well}
Fix any node $j$ of duration $X$.
If $t\in I_j$ and $Z<A$, then
\[
 \Pi_r(t,z)=P_r\quad(r\in\mathcal P_j),\qquad
 A(t,z)\le3X,\qquad \|z-C(t)\|<4w(X).
\]
\end{fact}

\begin{proof}[Proof of Fact~\ref{fact:rb-well}]
Fix $(t,z)$ with $0\le t\le S$ and $Z<A$. We prove by induction from
the root that each platform on $\mathcal P_j$ is at full height whenever
$t\in I_j$. At the root, the path is empty. Suppose the assertion holds
at $j$. The nonnegativity of the other platforms gives
\[
 A\le S+2t-\sum_{r\in\mathcal P_j}P_r=X+2(t-a_j)\le3X,
 \qquad
 \|z-C(t)\|\le w(Z)<w(A)\le w(3X)<4w(X).
\]
If $t\in I_k$ for a child $k$ of $j$, Fact~\ref{fact:rb-center-range}
at $k$ yields
\[
 d_D(z-U_k)
 \le w(D)+\|z-C(t)\|+\|C(t)-U_k\|
 <w(D)+4w(X)+4D^b\le9D^b<W.
\]
Since $p_D(a_k-t)=0$ and $b_k-t\ge G>W$, both cutoffs of $\Pi_k$
equal one. This proves the induction step since
$\mathcal P_k=\mathcal P_j\cup\{k\}$.
\end{proof}

\Needspace{6\baselineskip}
Inside the well, Fact~\ref{fact:rb-well} lets us express the acceleration
bound on a gap in terms of $w(Z)$.

\begin{fact}[Derivatives of $Z$]\label{fact:rb-z-derivatives}
At every point with $Z<A$,
\[
 \|\nabla Z\|\lesssim Z^{\frac{1}{\alpha}},\qquad
 \|\nabla^2 Z\|\lesssim Z^{\frac{2}{\alpha}-1}.
\]
\end{fact}

\begin{proof}[Proof of Fact~\ref{fact:rb-z-derivatives}]
Set $\rho=d_1(z-C(t))=w(Z)$. For $t\in[0,S]$, choose a gap containing
$t$ and let $X$ be the duration of its node. Facts~\ref{fact:rb-center-derivatives}
and~\ref{fact:rb-well} give
\[
 \rho<w(A)\le w(3X),\qquad
 \|C'\|\le63,\qquad \|C''\|\lesssim\frac{1}{w(X)}\lesssim\frac1\rho.
\]
Outside $[0,S]$ the curve is constant on each side, so the same
derivative bounds hold. Since $\|\nabla d_1\|\le1$ and
$\|\nabla^2d_1\|\le1/d_1$, the chain rule yields
\[
 \|\nabla\rho\|\le1+\|C'\|\lesssim1,\qquad
 \|\nabla^2\rho\|\le\frac{(1+\|C'\|)^2}{\rho}+\|C''\|
 \lesssim\frac1{\rho}.
\]
Differentiating $Z=\rho^{\frac{\alpha}{\alpha-1}}$, we obtain
\[
 \|\nabla Z\|\lesssim\frac Z\rho=Z^{\frac{1}{\alpha}},\qquad
 \|\nabla^2Z\|\lesssim
 \frac{Z}{\rho^2}\|\nabla\rho\|^2+\frac{Z}{\rho}\|\nabla^2\rho\|
 \lesssim Z^{\frac{2}{\alpha}-1}.\qedhere
\]
\end{proof}

\Needspace{15\baselineskip}
While the center waits at a child's exit, the width of the well is
controlled by the child scale $w(D)$. After departure, given $U_j$,
a point $(t,z)$ in the well determines the first coordinate of the
next endpoint to within $5w(X)$.

\begin{fact}[Localization on an outgoing gap]\label{fact:rb-outgoing-localization}
Let $e=(j,i)$ with $1\le i\le n$ and $T_e-G\le t\le T_e$. For the last
gap of the root, also allow $t>S$ with $T_e=S$. If $Z(t,z)<A(t,z)$, then
\[
 \begin{aligned}
 \theta_e(t)=0\quad&\Longrightarrow\quad
       \|z-U_j-v_i\|<7w(D),\\
 \theta_e(t)>0\quad&\Longrightarrow\quad
 \bigl|(u_{i+1})_1-(z-U_j)_1-(-1)^{n-i}p_X(T_e-t-2W)\bigr|
 \le5w(X).
 \end{aligned}
\]
\end{fact}

\begin{proof}[Proof of Fact~\ref{fact:rb-outgoing-localization}]
First suppose $t\le T_e$. Let $k$ be child $i$ of $j$, so
$b_k=T_e$ and $U_k=U_j+u_i$. By Fact~\ref{fact:rb-well},
$\|z-C(t)\|<4w(X)$ and the platforms on $\mathcal P_j$ are at full height.

\smallskip
\noindent\textbf{Before departure.}
If $\theta_e(t)=0$, then $C(t)=U_k+V_i=U_j+v_i$ and
\[
 T_e-t-2W\ge p_X(T_e-t-2W)\ge L_e>0.
\]
Thus the first cutoff of $\Pi_k$ equals one. Since $t\ge a_k+D$,
$p_D(a_k-t)=0$. Moreover,
\[
 d_D(z-U_k)\le w(D)+\|z-C(t)\|+\|V_i\|
 <w(D)+4w(X)+3D^b\le8D^b<W.
\]
Hence $\Pi_k=P_k$. Summing the full heights on $\mathcal P_k$ and
using $G<2D$ from Fact~\ref{fact:rb-gaps} gives
\[
 A\le S+2t-\sum_{r\in\mathcal P_k}P_r
 =D+2(t-a_k)\le3D+2G<7D.
\]
It follows that $\|z-U_j-v_i\|=\|z-C(t)\|<w(A)<7w(D)$.

\smallskip
\noindent\textbf{After departure.}
If $\theta_e(t)>0$, set $H=p_X(T_e-t-2W)$. Since
$\theta_e(t)=p_X(L_e-H)>0$, we have $L_e-H>0$ and
\[
 0\le L_e-\theta_e(t)-H=(L_e-H)-p_X(L_e-H)\le w(X).
\]
By Facts~\ref{fact:rb-endpoints} and~\ref{fact:rb-motion},
\[
 (C(t)-U_j)_1=(u_{i+1})_1-(-1)^{n-i}\bigl(L_e-\theta_e(t)\bigr).
\]
Consequently,
\[
 \bigl|(u_{i+1})_1-(z-U_j)_1-(-1)^{n-i}H\bigr|
 \le\|z-C(t)\|+|L_e-\theta_e(t)-H|\le5w(X).
\]

Finally, on the last gap of the root with $t>S$, we have $X=S$,
$\theta_e(t)=L_e$, $H=0$, and $C(t)=U_j+u_{n+1}$.
By Fact~\ref{fact:rb-depth}, $\|z-C(t)\|<w(A)\le w(4S)<4w(S)$,
which gives the second bound.
\end{proof}

\Needspace{25\baselineskip}
\section{Missing Proofs in Section~\ref{sec:riverbed-hard-family}}
\label{app:missing-proofs-sec3}

\subsection{Proof of Lemma~\ref{lem:rb-stage-geometry}}
\label{app:proof-rb-stage-geometry}

\oracleLocality*

\begin{proof}[Proof of Lemma~\ref{lem:rb-stage-geometry}]
Fact~\ref{fact:rb-platform-contributions} gives both decompositions of
$\Pi$. It remains to locate the well.

\smallskip
\noindent\textbf{(i) Child interval.}
Suppose $t\in[a_k,a_k+D]$ and $d_D(z-U_k)>W$. By~\eqref{rb:platforms},
\[
 \Pi_k(t,z)=P_k\,s\left(2-\frac{d_D(z-U_k)}{W}\right)<P_k.
\]
If $Z(t,z)<A(t,z)$, Fact~\ref{fact:rb-well} applied at $k$ would give
$\Pi_k(t,z)=P_k$ since $k\in\mathcal P_k$. Thus $Z(t,z)\ge A(t,z)$.

\smallskip
\noindent\textbf{(ii) Gap.}
Every gap of $j$ lies in $I_j$. Hence Fact~\ref{fact:rb-well} applied
at $j$ gives $\|z-C(t)\|<4w(X)$ whenever $Z(t,z)<A(t,z)$.
\end{proof}

\Needspace{9\baselineskip}
\subsection{Proof of Lemma~\ref{lem:rb-regularity}}
\label{app:proof-rb-regularity}

\regularityAndGap*

We combine the derivative estimates for $A$ and $Z$ from
Appendices~\ref{app:rb-platforms} and~\ref{app:rb-well}. For $\alpha>2$,
the gradient bound is largest at the coarsest scale and the Hessian
bound at the finest. To obtain a uniform H\"older bound, we retain the
local scale in both estimates and control its variation along a segment.

\Needspace{7\baselineskip}
Near the center, $Z$ can be much smaller than $A$. To retain the
cancellation between $A$ and the cubic term, we substitute~\eqref{rb:depth}
into~\eqref{rb:global} and write
\begin{equation}\label{eq:app3-height}
 U:=A-\frac{(A-Z)_+^3}{A^2},\qquad
 g_S=-S-t+2p_S(t-S)+U+\frac{d_S(z)}{512}.
\end{equation}

Outside the well, $U=A$. Inside the well,
$U=Z\bigl(3-3\frac{Z}{A}+\frac{Z^2}{A^2}\bigr)$, so $Z\le U\le3Z$.
Thus $U$ gives a common scale for the two regions.

\Needspace{11\baselineskip}
The key estimate inside the well is $0\le\partial_A U\le3(Z/A)^2$.
Together with Fact~\ref{fact:rb-depth-derivatives}, it bounds the contribution
of $\nabla A$ to $\nabla U$ by a constant times $Z^{\frac{1}{\alpha}}$.\par\nopagebreak[4]
\begin{fact}[Pointwise derivative bounds]\label{fact:rb-pointwise}
Throughout $\R^d$, we have $1\le U\le\min\{A,3Z\}$ and
\[
 \|\nabla U\|+\|\nabla g_S\|\lesssim U^{\frac{1}{\alpha}},\qquad
 \|\nabla^2g_S\|\lesssim U^{\frac{2}{\alpha}-1}.
\]
\end{fact}

\begin{proof}[Proof of Fact~\ref{fact:rb-pointwise}]
By~\eqref{eq:app3-height}, $U\le A$. Since $Z\le U\le3Z$ inside the
well and $U=A$ outside, Fact~\ref{fact:rb-depth} and $Z\ge1$ give
$1\le\min\{A,Z\}\le U\le\min\{A,3Z\}\le4S$.

Set $r=\min\{\frac{Z}{A},1\}$. Differentiating $U$ with respect to $A$ and $Z$ gives
\begin{equation}\label{eq:app3-cubic}
 u:=U_A=r^2(3-2r),\qquad v:=U_Z=3(1-r)^2,\qquad
 \nabla^2_{A,Z}U=-\frac{6(1-r)}{A}(-r,1)^{\otimes2}.
\end{equation}
For $Z<A$ we have $u\le3r^2$, $v\le3$ and
$rA^{\frac{1}{\alpha}}=r^{1-\frac{1}{\alpha}}Z^{\frac{1}{\alpha}}
\le Z^{\frac{1}{\alpha}}$. By the chain rule and
Facts~\ref{fact:rb-depth-derivatives} and~\ref{fact:rb-z-derivatives},
\[
 \begin{aligned}
 \|\nabla U\|&\le u\|\nabla A\|+v\|\nabla Z\|
 \lesssim r^2 A^{\frac{1}{\alpha}}+Z^{\frac{1}{\alpha}}
 \lesssim Z^{\frac{1}{\alpha}},\\
 \|\nabla^2U\|&\le u\|\nabla^2 A\|+v\|\nabla^2 Z\|
   +\frac{6}{A}\|\nabla Z-r\nabla A\|^2\\
 &\lesssim A^{\frac{2}{\alpha}-1}+Z^{\frac{2}{\alpha}-1}
   +\frac{Z^{\frac{2}{\alpha}}}{A}\lesssim Z^{\frac{2}{\alpha}-1}.
 \end{aligned}
\]
The term with $\frac{6}{A}$ comes from the matrix
in~\eqref{eq:app3-cubic}, and the last step uses $Z<A$ and
$\frac{2}{\alpha}-1\le0$. Here
$Z\le U\le3Z$, so both bounds hold with $U$ in place of $Z$. For
$Z\ge A$ we have $r=1$, so $U$ agrees with $A$ through second order and
Fact~\ref{fact:rb-depth-derivatives} gives the same bounds with $U=A$. The other terms
of~\eqref{eq:app3-height} have bounded gradients and Hessians of order
$\frac{1}{w(S)}\lesssim U^{\frac{2}{\alpha}-1}$, as $U\le4S$. Since
$U\ge1$,
\[
 \|\nabla g_S\|\lesssim1+\|\nabla U\|\lesssim U^{\frac{1}{\alpha}},
 \qquad
 \|\nabla^2g_S\|\lesssim\frac{1}{w(S)}+\|\nabla^2U\|
 \lesssim U^{\frac{2}{\alpha}-1}.\qedhere
\]
\end{proof}

\Needspace{12\baselineskip}
The bound on $U$ in Fact~\ref{fact:rb-pointwise} controls the initial gap.
The bound on $\nabla U$ controls how fast the local scale $w(U)$ can
vary between two points.\par\nopagebreak[4]
\begin{proof}[Proof of Lemma~\ref{lem:rb-regularity}]
By Fact~\ref{fact:rb-depth}, $A\ge1$ everywhere. Since $s$ and
$x\mapsto(x_+)^3$ are $C^2$, the construction and~\eqref{eq:app3-height}
give $g_S\in C^2(\R^d)$.

Since $C(0)=0$, we have $Z(0,0)=1$ and thus $U(0,0)\le3$ by
Fact~\ref{fact:rb-pointwise}. Also, $p_S(-S)=0$ and $d_S(0)=w(S)$.
For the lower bound on $g_S$, we use $U\ge1$, $d_S\ge0$,
$p_S(t-S)\ge(t-S)_+-w(S)$ and the identity $-t+2(t-S)_+=|t-S|-S$.
This gives
\[
 g_S(0)\le-S+3+\frac{w(S)}{512},\qquad
 g_S(t,z)\ge-2S+|t-S|-2w(S).
\]
Since $w(S)=o(S)$, we conclude that
$g_S(0)-\inf g_S\le S+3+\bigl(2+\frac{1}{512}\bigr)w(S)\le3S$.

To prove the H\"older bound, set $\gamma=\frac{1}{\alpha-1}$.
Then $\beta\le\gamma\le1$ since $2\le\alpha\le\frac{1+\beta}{\beta}$.
Using $w(U)^{1+\gamma}=U$, we rewrite Fact~\ref{fact:rb-pointwise} as
\[
 \|\nabla U\|+\|\nabla g_S\|\lesssim w(U)^\gamma,\qquad
 \|\nabla^2g_S\|\lesssim w(U)^{\gamma-1}.
\]
In particular, $w(U)$ is $K$-Lipschitz for some constant $K\ge1$, since
\[
 \|\nabla w(U)\|=\left(1-\frac{1}{\alpha}\right)
 U^{-\frac{1}{\alpha}}\|\nabla U\|\le K.
\]

Fix $x\ne y$ and write $\ell=\|x-y\|$ and $H=\max_{[x,y]}w(U)$.
When $\gamma<1$, the Hessian estimate involves a negative power of
$w(U)$, so we need a lower bound on $w(U)$ along the segment.
If $\ell\le\frac{H}{2K}$, Lipschitz continuity
gives $\min_{[x,y]}w(U)\ge H-K\ell\ge\frac{H}{2}$. Integrating along
the segment and using $\ell\le H$, we obtain
\[
 \|\nabla g_S(x)-\nabla g_S(y)\|
 \le\ell\max_{[x,y]}\|\nabla^2g_S\|
 \lesssim\ell H^{\gamma-1}
 \le\ell^\beta H^{\gamma-\beta}.
\]
If $\ell>\frac{H}{2K}$, the gradient bounds at the endpoints suffice
because $H<2K\ell$. Indeed,
\[
 \|\nabla g_S(x)-\nabla g_S(y)\|
 \le\|\nabla g_S(x)\|+\|\nabla g_S(y)\|
 \lesssim H^\gamma\le(2K)^\beta\ell^\beta H^{\gamma-\beta}.
\]
Since $U\le A\le4S$, we have $H\le w(4S)$. Thus in both cases,
using $\gamma\ge\beta$, we obtain
\[
 \frac{\|\nabla g_S(x)-\nabla g_S(y)\|}{\|x-y\|^\beta}
 \lesssim H^{\gamma-\beta}
 \lesssim w(S)^{\gamma-\beta}
 =\frac{w(S)^{1+\gamma}}{w(S)^{1+\beta}}
 =\frac{S}{w(S)^{1+\beta}}.\qedhere
\]
\end{proof}

\Needspace{9\baselineskip}
\subsection{Proof of Lemma~\ref{lem:rb-localization}}
\label{app:proof-rb-localization}

\gradientLocalization*

On $[0,S]$, both the center and the platforms can vary. To separate
their contributions to the gradient, we differentiate in the direction
$(1,C'(t))$, which keeps $z-C(t)$ fixed. We show that a small gradient
would force a platform to rise in this direction. We then examine how
the two cutoffs in~\eqref{rb:platforms} restrict such a rise.

Set $F:=g_S-\frac{d_S(z)}{512}$. Since $\|\nabla d_S\|\le1$, a lower
bound of $\frac{1}{256}$ on $\|\nabla F\|$ gives
$\|\nabla g_S\|\ge\frac{1}{512}>\delta$.
For $0\le t\le S$, \eqref{rb:depth} and~\eqref{eq:app3-height} give
\[
 A=S+2t-\Pi,\qquad F=-S-t+U,\qquad
 \nabla F=-(1,0)+u\nabla A+v\nabla Z,
\]
where, by~\eqref{eq:app3-cubic},
$r=\min\{\frac{Z}{A},1\}$, $u=r^2(3-2r)$ and $v=3(1-r)^2$.
Write $\mathcal D:=\partial_t+C'(t)\cdot\nabla_z$.

\Needspace{6\baselineskip}
\begin{fact}[Necessary conditions for a small gradient]\label{fact:rb-small-gradient}
For $0\le t\le S$,
\[
 \|\nabla F\|\le\frac{1}{256}
 \quad\Longrightarrow\quad
 u>\frac{3}{4}\quad\text{and}\quad \mathcal D\Pi>\frac{1}{3}.
\]
\end{fact}

\begin{proof}[Proof of Fact~\ref{fact:rb-small-gradient}]
Suppose that $\|\nabla F\|\le\frac{1}{256}$. Since $\mathcal D Z=0$,
we have $\mathcal D F=-1+u\mathcal D A$. The gaps cover $[0,S]$, so
Fact~\ref{fact:rb-center-derivatives} gives $\|C'(t)\|\le63$ throughout
this interval. Hence
\[
 |-1+u\mathcal D A|=|\mathcal D F|
 \le\sqrt{1+63^2}\,\|\nabla F\|\le\frac{1}{4},
\]
and therefore
\begin{equation}\label{eq:app3-direction}
 \frac{3}{4}\le u\mathcal D A=u(2-\mathcal D\Pi)\le\frac{5}{4}.
\end{equation}

The lower bound in~\eqref{eq:app3-direction} keeps $z$ away from the
center. Indeed, $u\le3r^2$ and Fact~\ref{fact:rb-depth-derivatives} give
\[
 \frac{3}{4}\le u|\mathcal D A|
 \le3\left(\frac{Z}{A}\right)^2\sqrt{1+63^2}\,\|\nabla A\|
 \lesssim Z^2 A^{\frac{1}{\alpha}-2}.
\]
At the stopping node in Fact~\ref{fact:rb-depth},
$A\ge\frac{D}{2}$ and $D\ge S_0^{b+\eta}$. Thus
$Z\gtrsim A^{1-\frac{1}{2\alpha}}\to\infty$ uniformly as $S_0\to\infty$.
Differentiating $w(Z)^2=1+\|z-C(t)\|^2$ yields
\[
 \|\nabla_z Z\|
 =\frac{\alpha}{\alpha-1}Z^{\frac{1}{\alpha}}
 \sqrt{1-\frac{1}{w(Z)^2}}\ge\frac{1}{2}Z^{\frac{1}{\alpha}}.
\]

We next show that $v$ must be small. Since $r\le1$ and $rA\le Z$, we have
$r^2 A^{\frac{1}{\alpha}}=r^{2-\frac{1}{\alpha}}(rA)^{\frac{1}{\alpha}}
\le Z^{\frac{1}{\alpha}}$. By~\eqref{eq:app3-platform},
\[
 u\|\nabla_z\Pi\|\le3r^2\|\nabla\Pi\|
 =o\bigl(r^2 A^{\frac{1}{\alpha}}\bigr)
 =o\bigl(Z^{\frac{1}{\alpha}}\bigr).
\]
Using $\nabla_z F=-u\nabla_z\Pi+v\nabla_z Z$ and
$\|\nabla_z F\|\le\frac{1}{256}$, we obtain
\[
 0\le v\le\frac{\|\nabla_z F\|+u\|\nabla_z\Pi\|}{\|\nabla_z Z\|}
 \le\frac{1}{128}Z^{-\frac{1}{\alpha}}+o(1)=o(1).
\]
Since $0\le1-u=(1-r)^2(1+2r)\le3(1-r)^2=v$, we have $u>\frac{3}{4}$
for sufficiently large $S_0$. The upper bound in~\eqref{eq:app3-direction}
now gives $\mathcal D\Pi\ge2-\frac{5}{4u}>\frac{1}{3}$.
\end{proof}

By Fact~\ref{fact:rb-small-gradient}, it remains to consider points
with $\nabla\Pi\ne0$. For the next two facts, fix such a point $(t,z)$
with $0\le t\le S$. Let $j$ be the stopping node for $(t,z)$ in
Appendix~\ref{app:rb-platforms}. Thus $t\in I_j$ and no child $k$ of $j$
satisfies both $t\in I_k$ and $d_D(z-U_k)\le W$.

A platform has zero gradient wherever it vanishes or attains its full
height. Thus Facts~\ref{fact:rb-platforms} and~\ref{fact:rb-depth}
give a unique child $k$ of $j$ such that
\[
 \nabla\Pi=\nabla\Pi_k\ne0,\qquad a_k-2W<t<b_k.
\]
Write $h=z-U_k$ and let $X,D,W$ and $G$ refer to $j$.

\Needspace{9\baselineskip}
Once the child interval begins, $\Pi_k$ is nonincreasing in $t$ at fixed
$z$. Inside the well we also need to control how $\Pi_k$ changes as the
center moves away from $U_k$.\par\nopagebreak[4]
\begin{fact}[During and after the child interval]\label{fact:rb-outgoing}
If $t\ge a_k$, then
\[
 Z\ge A\quad\Longrightarrow\quad \partial_tF\ge1,\qquad
 Z<A\quad\Longrightarrow\quad \mathcal D\Pi\le0.
\]
\end{fact}

\begin{proof}[Proof of Fact~\ref{fact:rb-outgoing}]
Since $p_D(a_k-t)=0$, only the first cutoff in~\eqref{rb:platforms}
depends on $t$. The second is nonincreasing in $\|h\|$ and equals one
for $d_D(h)\le W$. Thus
\[
 \partial_t\Pi\le0,\qquad
 \nabla_z\Pi=-\lambda h,\qquad
 \lambda\ge0,\qquad \lambda>0\ \Longrightarrow\ d_D(h)>W.
\]
If $Z\ge A$, then $u=1$ and $v=0$, so $\partial_tF=1-\partial_t\Pi\ge1$.

Suppose that $Z<A$. If $t\in I_k$, the stopping rule gives $d_D(h)>W$,
so Lemma~\ref{lem:rb-stage-geometry}(i) would imply $Z\ge A$.
Hence $a_k+D<t<b_k$. Writing $i$ for the index of $k$, we see that
$t$ lies in its outgoing gap $e=(j,i)$.
By Facts~\ref{fact:rb-endpoints} and~\ref{fact:rb-motion},
\[
 C(t)=U_k+V_i+\frac{\theta_e(t)}{L_e}y_e,\qquad \|V_i\|\le3D^b.
\]
Lemma~\ref{lem:rb-stage-geometry}(ii) gives $\|z-C(t)\|<4w(X)$.
Since $w(X)\le D^b=\frac{W}{20}$, we obtain
\[
 \left\|h-\frac{\theta_e(t)}{L_e}y_e\right\|
 =\|V_i+z-C(t)\|\le3D^b+4w(X)<\frac{W}{2}.
\]
If $\lambda>0$, then $\|h\|>\sqrt{W^2-w(D)^2}>\frac{W}{2}$, so
\[
 \frac{\theta_e(t)}{L_e}\langle h,y_e\rangle
 \ge\|h\|\left(\|h\|-\left\|h-\frac{\theta_e(t)}{L_e}y_e\right\|\right)>0.
\]
Since $\theta_e(t)\ge0$, we have $\lambda\langle h,y_e\rangle\ge0$
in both cases. By~\eqref{rb:center} and $p_X'\ge0$, we have
$C'(t)=\frac{\theta_e'(t)}{L_e}y_e$ with $\theta_e'(t)\ge0$. Thus
\[
 \mathcal D\Pi=\partial_t\Pi-
 \lambda\frac{\theta_e'(t)}{L_e}\langle h,y_e\rangle\le0.\qedhere
\]
\end{proof}

\Needspace{8\baselineskip}
Before $a_k$, the platform can rise while the center waits at $U_k$.
Here the second cutoff in~\eqref{rb:platforms} controls both derivatives
of $\Pi_k$. We use it to bound $\mathcal D\Pi$ by the spatial gradient
of $F$.\par\nopagebreak[4]
\begin{fact}[Before the child interval]\label{fact:rb-incoming}
If $t<a_k$ and $u>\frac{3}{4}$, then
\[
 \mathcal D\Pi\le27\|\nabla_z\Pi\|\le36\|\nabla_z F\|.
\]
\end{fact}

\begin{proof}[Proof of Fact~\ref{fact:rb-incoming}]
Let $e$ be the gap preceding $k$. Since $T_e=a_k$ and $a_k-2W<t<a_k$,
Fact~\ref{fact:rb-motion} gives $C(t)=U_k$ and $C'(t)=0$. In particular,
$\mathcal D\Pi=\partial_t\Pi$ and $w(Z)^2=1+\|h\|^2$.

We first bound $\|h\|$ from below. Since $3r^2\ge u>\frac{3}{4}$, we
have $r>\frac{1}{2}$. By Fact~\ref{fact:rb-depth},
\[
 Z>\frac{A}{2}\ge\frac{D}{4},\qquad
 w(Z)\ge\frac{w(D)}{4},\qquad
 \|h\|=\sqrt{w(Z)^2-1}\ge\frac{w(D)}{8}
\]
for sufficiently large $S_0$. Thus $d_D(h)\le\sqrt{1+8^2}\,\|h\|$.

The first cutoff in~\eqref{rb:platforms} equals one since $b_k-t>D+G$.
With $\phi=2-\frac{d_D(h)+p_D(a_k-t)}{W}$, differentiation gives
\[
 \partial_t\Pi=\frac{P_k}{W}s'(\phi)p_D'(a_k-t),\qquad
 -\nabla_z\Pi=\frac{P_k}{W}s'(\phi)\frac{h}{d_D(h)}.
\]
Using $0\le p_D'\le3$ from the proof of Fact~\ref{fact:rb-center-derivatives},
we obtain
\[
 \mathcal D\Pi
 =p_D'(a_k-t)\frac{d_D(h)}{\|h\|}\|\nabla_z\Pi\|
 \le3\sqrt{1+8^2}\,\|\nabla_z\Pi\|\le27\|\nabla_z\Pi\|.
\]
Both $-\nabla_z\Pi$ and $\nabla_z Z$ are nonnegative multiples of $h$.
Their contributions to $\nabla_z F$ therefore add, giving
\[
 \|\nabla_z F\|=u\|\nabla_z\Pi\|+v\|\nabla_z Z\|
 \ge\frac{3}{4}\|\nabla_z\Pi\|.\qedhere
\]
\end{proof}

\Needspace{9\baselineskip}
\begin{proof}[Proof of Lemma~\ref{lem:rb-localization}]
Suppose first that $0\le t\le S$ and $\|\nabla F\|\le\frac{1}{256}$.
By Fact~\ref{fact:rb-small-gradient}, $u>\frac{3}{4}$ and
$\mathcal D\Pi>\frac{1}{3}$. For the unique child $k$ with
$\nabla\Pi_k\ne0$, Fact~\ref{fact:rb-outgoing} rules out $t\ge a_k$.
If $t<a_k$, Fact~\ref{fact:rb-incoming} gives
\[
 \|\nabla F\|\ge\|\nabla_z F\|\ge\frac{\mathcal D\Pi}{36}
 >\frac{1}{108}>\frac{1}{256},
\]
a contradiction. Hence, throughout $[0,S]$,
\[
 \|\nabla g_S\|\ge\|\nabla F\|-\frac{\|\nabla d_S\|}{512}
 >\frac{1}{512}>\delta.
\]

Outside $[0,S]$, the platforms vanish by Fact~\ref{fact:rb-platforms}
and the center is constant on each side by~\eqref{rb:center}. Thus
$A$ depends only on $t$ and $Z$ only on $z$ on each of these intervals.

For $t<0$, we have $C(t)=0$ and $A\ge S-2w(S)$ by the proof of
Fact~\ref{fact:rb-depth}. If $\|z\|\le\frac{w(S)}{4}$, then
$w(Z)=\sqrt{1+\|z\|^2}\le1+\frac{w(S)}{4}$, so
\[
 r\le\frac{Z}{A}
 \le\frac{S}{S-2w(S)}
 \left(\frac{1}{w(S)}+\frac{1}{4}\right)^{\frac{\alpha}{\alpha-1}}
 \le\frac{1}{4}+o(1).
\]
Since $u\le3r^2$ and $p_S'\ge0$, \eqref{rb:depth}
and~\eqref{eq:app3-height} give
\[
 \partial_t g_S=-1+2u(1-p_S'(-t))\le-1+6r^2\le-\frac{1}{2}.
\]
If $\|z\|>\frac{w(S)}{4}$, both $v\nabla_z Z$ and $\nabla d_S(z)$
point radially outward or vanish. Consequently,
\[
 \|\nabla g_S\|\ge\|\nabla_z g_S\|
 \ge\frac{\|z\|}{512\sqrt{w(S)^2+\|z\|^2}}
 \ge\frac{1}{512\sqrt{17}}>\delta.
\]

It remains to consider $t>S$. Here $C(t)=C(S)$ and
$\partial_t A=2-2p_S'(t-S)$, so
\[
 \partial_t g_S=-1+2p_S'(t-S)+2u(1-p_S'(t-S))
 =1-2(1-u)(1-p_S'(t-S)).
\]
If $Z\ge A$, then $u=1$. If $t\ge S+w(S)$, then $p_S'(t-S)=1$.
In either case $\partial_t g_S=1$. Thus $\|\nabla g_S\|\le\delta$
requires $S<t<S+w(S)$ and $Z<A$. Since $A\le4S$ by
Fact~\ref{fact:rb-depth}, we obtain
\[
 \|z-C(S)\|\le w(Z)<w(A)\le w(4S)\le4w(S).\qedhere
\]
\end{proof}

\section{Missing Proofs in Section~\ref{sec:lower-bound}}
\label{app:missing-proofs-sec4}

\subsection{Proof of Lemma~\ref{lem:rb-one-query}}
\label{app:proof-rb-one-query}

\oneQueryBounds*

All implicit constants in this subsection depend only on $d$.
Condition on $\mathcal H$, which fixes the query $(t,z)$ and the entrance
$U_j$. In both parts, we first bound the probabilities of hitting the
entrance balls. In the outgoing gap, we also bound the probability of
hitting the well before and after the center leaves $U_j+v_i$.

The scale of the exit $v_i=u_i+V_i$ depends on whether $u_i$ is known.
In (i), $u_i$ is fixed, so we take $\sigma=D^b$, the scale of $V_i$.
In (ii), we take $\sigma=R$, the scale of $u_i$. The subscript $\perp$
denotes the last $d-2$ coordinates.

\Needspace{10\baselineskip}
\begin{fact}[Conditional small-ball bounds]\label{fact:rb-small-ball}
Given $\mathcal H$, the vectors $v_i$ and $u_{i+1}$ are independent,
and their first coordinates are independent of their transverse coordinates.
For every $r>0$,
\[
 \sup_{x\in\R^{d-1}}\Prob(\|v_i-x\|\le r\mid\mathcal H)
 \lesssim\left(\frac{r}{\sigma}\right)^{d-1},\qquad
 \sup_{x\in\R^{d-2}}\Prob(\|(v_i)_\perp-x\|\le r\mid\mathcal H)
 \le\left(\frac{r}{\sigma}\right)^{d-2}.
\]
The same bounds hold with $R$ in place of $\sigma$ for $u_{i+1}$ in
both parts and for $u_i$ in (ii).
\end{fact}

\begin{proof}[Proof of Fact~\ref{fact:rb-small-ball}]
By the hypotheses of Lemma~\ref{lem:rb-one-query}, conditioning on
$\mathcal H$ preserves the product law of $(V_i,u_{i+1})$ in (i) and
of $(u_i,V_i,u_{i+1})$ in (ii). The independence assertions follow
from the product structure in~\eqref{rb:entrances} and~\eqref{rb:child-exits}
and the identity $v_i=u_i+V_i$.

In (i), $v_i$ is uniform on a translate of
$[\sigma,2\sigma]\times B_{d-2}(0,\sigma)$. In (ii), condition further
on $V_i$. Then $v_i$ is uniform on a translate of the same set or its
reflection. Comparing volumes gives the respective bounds
\[
 \frac{\operatorname{vol} B_{d-1}(0,r)}
 {\sigma\,\operatorname{vol} B_{d-2}(0,\sigma)}
 \lesssim\left(\frac{r}{\sigma}\right)^{d-1},\qquad
 \frac{\operatorname{vol} B_{d-2}(0,r)}
 {\operatorname{vol} B_{d-2}(0,\sigma)}
 =\left(\frac{r}{\sigma}\right)^{d-2}.
\]
In (ii), these bounds are uniform in $V_i$, so averaging over $V_i$
gives the stated bounds conditional on $\mathcal H$. The bounds for
$u_{i+1}$ and $u_i$ follow directly from~\eqref{rb:entrances}.
\end{proof}

Apply Fact~\ref{fact:rb-small-ball} with $r=2W$ to $u_{i+1}$ in both
parts and to $u_i$ in (ii). Each entrance ball contributes
$\mathcal{O}((W/R)^{d-1})$. It remains to bound the probability of $Z<A$ in
the outgoing gap $e=(j,i)$. Suppose $a_j+t_i+D\le t<T$ and recall
that $T_e=a_j+t_{i+1}$. For $t\le S$,
Facts~\ref{fact:rb-motion} and~\ref{fact:rb-well} give
\[
 C(t)=U_j+v_i+\frac{\theta_e(t)}{L_e}y_e,\qquad
 Z<A\quad\Longrightarrow\quad\|z-C(t)\|<4w(X).
\]
If $t>S$, then $T=\infty$ and $T_e=X=S$. The identity still holds
by~\eqref{rb:center}, since $C(t)=C(S)$ and $\theta_e(t)=L_e$.
Fact~\ref{fact:rb-depth} gives $A\le4S$, so $Z<A$ again implies
$\|z-C(t)\|<w(A)<4w(S)$.

\Needspace{9\baselineskip}
While the center waits at the exit of child $i$, a query in the well
satisfies $\|v_i-(z-U_j)\|<7w(D)$.\par\nopagebreak[4]
\begin{fact}[Hitting the well before departure]\label{fact:rb-before-departure}
In both (i) and (ii),
\[
 \Prob(Z<A,\ \theta_e(t)=0\mid\mathcal H)
 \lesssim\left(\frac{W}{R}\right)^{d-1}.
\]
\end{fact}

\begin{proof}[Proof of Fact~\ref{fact:rb-before-departure}]
By Fact~\ref{fact:rb-outgoing-localization},
\[
 \{Z<A,\ \theta_e(t)=0\}
 \subseteq\{\|v_i-(z-U_j)\|<7w(D)\}.
\]
The center $z-U_j$ of this ball is $\mathcal H$-measurable.
Since $\sigma\ge D^b$ and
$\frac{w(D)}{D^b}\le\frac{D^b}{R}=\frac{W}{20R}$ by
Lemma~\ref{lem:rb-scales}, Fact~\ref{fact:rb-small-ball} yields
\[
 \Prob(Z<A,\ \theta_e(t)=0\mid\mathcal H)
 \lesssim\left(\frac{w(D)}{\sigma}\right)^{d-1}
 \le\left(\frac{w(D)}{D^b}\right)^{d-1}
 \le\left(\frac{W}{20R}\right)^{d-1}.\qedhere
\]
\end{proof}

\Needspace{9\baselineskip}
After departure, we condition on the first coordinates of $v_i$ and
$u_{i+1}$. This fixes the fraction of the segment traversed by the
center and preserves the conditional independence of the transverse
coordinates by Fact~\ref{fact:rb-small-ball}.\par\nopagebreak[4]
\begin{fact}[Transverse coordinates]\label{fact:rb-transverse}
In both (i) and (ii),
\[
 \Prob(Z<A\mid\mathcal H,(v_i)_1,(u_{i+1})_1)
 \lesssim\left(\frac{w(X)}{\sigma}\right)^{d-2}.
\]
\end{fact}

\begin{proof}[Proof of Fact~\ref{fact:rb-transverse}]
Given $\mathcal H$, $(v_i)_1$ and $(u_{i+1})_1$, the quantities
$L_e=|(u_{i+1}-v_i)_1|$ and $\lambda=\frac{\theta_e(t)}{L_e}\in[0,1]$
are fixed by~\eqref{rb:center}. We have
\[
 (C(t)-U_j)_\perp=(1-\lambda)(v_i)_\perp+\lambda(u_{i+1})_\perp.
\]
Condition further on the vector with the smaller coefficient, choosing
either one in case of a tie. Since $Z<A$ implies
$\|(z-C(t))_\perp\|<4w(X)$, the other vector must lie in a ball of radius
\[
 \frac{4w(X)}{\max\{1-\lambda,\lambda\}}\le8w(X).
\]
Fact~\ref{fact:rb-small-ball} and $\sigma\le R$ bound the probability
by $\mathcal{O}((w(X)/\sigma)^{d-2})$ uniformly in the vector held fixed.
Averaging over this vector proves the claim.
\end{proof}

\Needspace{12\baselineskip}
\begin{proof}[Proof of Lemma~\ref{lem:rb-one-query}]
Let $I$ be the interval of radius $5w(X)$ centered at
$(z-U_j)_1+(-1)^{n-i}p_X(T_e-t-2W)$. Its endpoints are
$\mathcal H$-measurable, and Fact~\ref{fact:rb-outgoing-localization} gives
\[
 \{Z<A,\ \theta_e(t)>0\}\subseteq\{(u_{i+1})_1\in I\}.
\]
Given $\mathcal H$, $(u_{i+1})_1$ is uniform on an interval of length
$R$ by~\eqref{rb:entrances}. Applying Fact~\ref{fact:rb-transverse}
and averaging over the first coordinates, we obtain
\[
 \begin{aligned}
 \Prob(Z<A,\ \theta_e(t)>0\mid\mathcal H)
 &\le \E\!\left[\mathbf 1_{\{(u_{i+1})_1\in I\}}
 \Prob(Z<A\mid\mathcal H,(v_i)_1,(u_{i+1})_1)
 \,\middle|\,\mathcal H\right]\\
 &\lesssim\left(\frac{w(X)}{\sigma}\right)^{d-2}
 \Prob((u_{i+1})_1\in I\mid\mathcal H)
 \le\frac{10w(X)}{R}\left(\frac{w(X)}{\sigma}\right)^{d-2}.
 \end{aligned}
\]
By the union bound and Facts~\ref{fact:rb-small-ball}
and~\ref{fact:rb-before-departure}, hits on the entrance balls and hits on the
well before departure contribute $\mathcal{O}((W/R)^{d-1})$. In (i), $\sigma=D^b$ gives
\eqref{rb:prob-conn}. In (ii), $\sigma=R$ and \mbox{$w(X)\le W$} by
Lemma~\ref{lem:rb-scales}, so hits after departure also contribute
$\mathcal{O}((W/R)^{d-1})$, proving~\eqref{rb:prob-stage}.
\end{proof}

\paragraph{A finite distribution.}
Alternatively, draw each vector in~\eqref{rb:entrances} independently
and uniformly from the integer points of its support.
Let $\sigma\in\{D^b,R\}$. Since $\sigma\ge1$, counting the integers
in the interval and inscribing a cube in the ball gives
\[
 \begin{aligned}
 \#([\sigma,2\sigma]\cap\mathbb Z)&\ge\lfloor\sigma\rfloor\ge\frac{\sigma}{2},\\
 \#(B_{d-2}(0,\sigma)\cap\mathbb Z^{d-2})
 &\ge\left(2\left\lfloor\frac{\sigma}{\sqrt{d-2}}\right\rfloor+1\right)^{d-2}
 \gtrsim\sigma^{d-2}.
 \end{aligned}
\]
For $r\ge1$ and $k\in\{1,d-2,d-1\}$,
\[
 \sup_{x\in\R^k}\#(B_k(x,r)\cap\mathbb Z^k)\le(2r+1)^k\le(3r)^k.
\]
The radii used in the proof are at least one. The coordinate laws still
factor, so replacing volumes by these counts gives~\eqref{rb:prob}.
One may thus fix the algorithm's seed, average over this finite family,
and then average over the seed.

\Needspace{17\baselineskip}
\subsection{Proof of Lemma~\ref{lem:rb-progress}}
\label{app:proof-rb-progress}

\progressForSuccess*

\begin{proof}[Proof of Lemma~\ref{lem:rb-progress}]
Suppose that $\|\nabla g_S(\widehat x)\|\le\delta$. To prove $M=N$,
assume that some leaves remain uncounted when the output $\widehat x=(t,z)$
is scanned. If the root is a leaf, rule~3 gives $M=N=1$. Otherwise,
let $n$ be the number of children of the root.
By Lemma~\ref{lem:rb-localization}, $t>S$ and $Z(t,z)<A(t,z)$.
Since the last gap extends to infinity, both $\mathcal E_n^{\mathrm{conn}}$
and $\mathcal E_n^{\mathrm{stage}}$ occur. If the pointer lies in child
$i<n$, rule~1 with $k=n$ gives $M=N$. If $i=n$, rule~2 gives the same
conclusion since child $n$ contains the last leaf.

By Definition~\ref{def:rb-progress}, each scan ending under rule~3
counts exactly one unskipped leaf, whereas all other scans count only
skipped leaves. Since there are at most $q+1$ scans, including the
output, at least $N-q-1$ leaves are skipped.
\end{proof}

\Needspace{13\baselineskip}
\subsection{Proof of Lemma~\ref{lem:rb-candidate}}
\label{app:proof-rb-candidate}

\candidateQueries*

Fix a leaf $\ell$. We construct $Q_\ell$ using only $\mathcal F_\ell$,
without conditioning on the pointer reaching $\ell$. We simulate the
scans preceding $\ell$. Whenever a test requires an unavailable draw,
we simulate a miss. This suffices because a hit in such a test would
skip $\ell$.

We date each entrance draw by the start of its child and each exit draw
by the end of its node. Thus $\mathcal F_\ell$ is generated by the seed
and the draws dated by $a_\ell$. For child $j_k$ of $j$, the dates of
$u_k$ and $V_k$ are $a_j+t_k$ and $a_j+t_k+D$, respectively. The draw
$u_{k+1}$ is dated $a_j+t_{k+1}$. In particular, $u_{n+1}$ is the exit
draw of $j$, dated $a_j+X$ even when the last stage extends to infinity.

\Needspace{8\baselineskip}
\begin{fact}[Draws determining the oracle reply]\label{fact:rb-stage-draws}
For a fixed point $(t,z)$ with $t$ in stage $k$ of $j$, the draws
dated at or before $a_j+t_{k+1}$ determine the oracle reply and both
hit events for stage $k$. In the initial gap of $j$, the draws dated
at or before $a_j+t_1$ determine the reply.
\end{fact}

\begin{proof}[Proof of Fact~\ref{fact:rb-stage-draws}]
All entrances on $\mathcal P_j$ are sums of draws dated by $a_j$.
During child $k$, Facts~\ref{fact:rb-motion} and~\ref{fact:rb-platforms}
determine $C(t)$ and the nonzero platforms from these entrances,
$u_k$ and the draws in the subtree of $j_k$, all dated by $a_j+t_k+D$.

On gap $e=(j,k)$, Fact~\ref{fact:rb-motion} gives
\[
 C(t)=U_j+v_k+\frac{\theta_e(t)}{L_e}(u_{k+1}-v_k),
 \qquad v_k=u_k+V_k\ \text{for }k\ge1,\qquad v_0=0.
\]
By Fact~\ref{fact:rb-platform-contributions}, only platforms on $\mathcal P_j$
and those of adjacent children can contribute. All required draws are
dated by $a_j+t_{k+1}$. This includes $k=0$, when $u_1$ is the first
child's entrance or, for a leaf, its exit. For $t>S$, $C(t)=C(S)$ and $\Pi(t,z)=0$.
The same draws determine $C'(t)$ by~\eqref{rb:center} and continuity
at the endpoints. Since a vanishing platform has zero gradient, this
determines the reply in~\eqref{rb:global} and both hit events for $k\ge1$.
\end{proof}

\Needspace{9\baselineskip}
Fact~\ref{fact:rb-stage-draws} lets us evaluate a scan exactly when
the required draws are available. For the simulation, we need agreement
only on scans that leave $\ell$ uncounted.\par\nopagebreak[4]
\begin{fact}[Simulation of one scan]\label{fact:rb-simulate-scan}
For each fixed pointer $m<\ell$ and each $\mathcal F_\ell$-measurable
point $(t,z)$, the scan admits an $\mathcal F_\ell$-measurable simulated
count and reply. They agree with the true count $M_r$ and oracle reply
whenever $M_r<\ell$.
\end{fact}

\begin{proof}[Proof of Fact~\ref{fact:rb-simulate-scan}]
Follow Definition~\ref{def:rb-progress} starting at the root.
For $t<0$, the count is $m$ and the reply depends only on $(t,z)$.
Otherwise, at each node $j$ reached by the scan, the pointer $m$
lies in $j$, so $a_j\le a_m<a_\ell$. Thus all entrances on
$\mathcal P_j$ are known. If $j$ is the leaf $m$, rule~3 gives
$M_r=m$, and the reply is known by Fact~\ref{fact:rb-stage-draws}
since $a_m+S_m\le a_\ell$.

If $j$ is internal, let $j_i$ contain $m$. Then
$a_j+t_i\le a_m$, so $u_i$ is known. In the initial gap or an earlier
stage $k<i$, rule~3 gives $M_r=m$. Fact~\ref{fact:rb-stage-draws}
determines the reply since
\[
 a_j+t_1\le a_j+t_i\le a_m,\qquad
 a_j+t_{k+1}\le a_j+t_i\quad(k<i).
\]
If $t$ lies in the interval of $j_i$, descend to $j_i$ and repeat.

Two cases remain. In a future stage $k>i$, we test
$\mathcal E_k^{\mathrm{stage}}$ under rule~1. In the outgoing gap of
$j_i$, we set $k=i$ and test $\mathcal E_i^{\mathrm{conn}}$ under rule~2. If
$a_j+t_{k+1}\le a_\ell$, Fact~\ref{fact:rb-stage-draws} determines
the test and the reply. Otherwise,
\[
 a_j+t_i\le a_m<a_\ell<a_j+t_{k+1},
\]
so $\ell$ lies in one of the children $j_i,\ldots,j_k$. A hit under
rule~1 counts through the last leaf of $j$. A hit under rule~2 counts
through the last leaf of $j_i$, which contains $\ell$ when $k=i$.
Either hit gives $M_r\ge\ell$.

We therefore simulate a miss by returning the count $m$ and the reply
\[
 \mathcal O_{B_S}(t,z)
 -\sum_{h\in\mathcal P_j}\mathcal O_{\Pi_h}(t,z)
 -\begin{cases}
 0,& k>i,\\
 \mathcal O_{\Pi_{j_i}}(t,z),& k=i.
 \end{cases}
\]
All terms depend only on known entrances by~\eqref{rb:platforms}.
On a stage miss, $\|z-U_j-u_k\|>2W$ excludes the platform of $j_k$.
During child $k$, Lemma~\ref{lem:rb-stage-geometry}(i) then gives
$Z\ge A$ and excludes all descendant platforms. In gap $k$, either
type of miss implies $Z\ge A$ and excludes the next child's platform
if it exists. By Lemma~\ref{lem:rb-stage-geometry}(ii), only a
connection miss can leave the additional platform $\Pi_{j_i}$.
For $t>S$, all platforms vanish. The well and its gradient vanish
when $Z\ge A$, so the displayed reply is exact on a miss.
Thus the simulation is $\mathcal F_\ell$-measurable and can disagree
with the true scan only if $M_r\ge\ell$.
\end{proof}

\Needspace{7\baselineskip}
We now run the algorithm with its original seed, using
Fact~\ref{fact:rb-simulate-scan} while the simulated pointer is less
than $\ell$. A simulated miss may produce a transcript that no instance
generates. We take the algorithm's decision maps to be measurable and
defined on all transcripts, subject to the original query budget. For the
finite family in Appendix~\ref{app:proof-rb-one-query}, we may instead
fix the seed and extend the maps arbitrarily to unreachable transcripts.

\Needspace{14\baselineskip}
If a simulated scan starts at $\ell$, let $Q_\ell$ be its point,
whether a query or the output. We stop before evaluating that scan.
If no such scan occurs, set $Q_\ell=(-1,0)$.\par\nopagebreak[4]
\begin{fact}[Agreement at the target leaf]\label{fact:rb-candidate-agreement}
The point $Q_\ell$ is $\mathcal F_\ell$-measurable. If $M_{r-1}=\ell-1$
in the actual run, then scan $r$ uses $Q_\ell$.
\end{fact}

\begin{proof}[Proof of Fact~\ref{fact:rb-candidate-agreement}]
The initial pointer is $1$ and the first point depends only on the seed.
Given an $\mathcal F_\ell$-measurable simulated pointer and point,
apply Fact~\ref{fact:rb-simulate-scan} separately for each possible
pointer value $m<\ell$. The simulated count and reply, and hence the
next pointer and point, remain $\mathcal F_\ell$-measurable. Each scan
counts at least one leaf, so the simulation terminates within $N$ scans
and $Q_\ell$ is $\mathcal F_\ell$-measurable.

Suppose $M_{r-1}=\ell-1$ in the actual run. Then $M_s<\ell$ for every
$s<r$. Starting from the same seed, the two runs agree through scan
$r-1$ by induction. Indeed, if they agree before scan $s<r$, they scan
the same point with the same pointer, so Fact~\ref{fact:rb-simulate-scan}
gives identical counts and replies. The next point at scan $r$ is
therefore $Q_\ell$ in both runs.
\end{proof}

\Needspace{10\baselineskip}
\begin{proof}[Proof of Lemma~\ref{lem:rb-candidate}]
By Fact~\ref{fact:rb-candidate-agreement}, $Q_\ell=(t,z)$ is a candidate
query. Fix an ancestor $j$ of $\ell$ and let $j_i$ contain $\ell$. Since
\[
 a_j+t_i\le a_\ell<a_j+t_i+D<a_j+t_{i+1},
\]
$U_j$ and $u_i$ are $\mathcal F_\ell$-measurable, whereas $V_i$ and
$u_{i+1}$ are dated after $a_\ell$. For every $k>i$, the draws
$u_k,V_k,u_{k+1}$ are also dated after $a_\ell$. By the independence
of the draws in~\eqref{rb:entrances} and of the seed from the instance,
the pair $(V_i,u_{i+1})$ and each triple $(u_k,V_k,u_{k+1})$ for $k>i$
are independent of $\mathcal F_\ell$.

Evaluate the hit events at $Q_\ell$. By Definition~\ref{def:rb-progress}
and Fact~\ref{fact:rb-candidate-agreement},
\[
 \mathcal E_{\mathrm f}(\ell,j)\subseteq
 \bigcup_{k=i+1}^{n}\mathcal E_k^{\mathrm{stage}},\qquad
 \mathcal E_{\mathrm c}(\ell,j)\subseteq\mathcal E_i^{\mathrm{conn}}.
\]
Given $\mathcal F_\ell$, the time $t$ is fixed and belongs to at most
one future stage. Applying Lemma~\ref{lem:rb-one-query} with
$\mathcal H=\mathcal F_\ell$ gives
\[
 \begin{aligned}
 \Prob(\mathcal E_{\mathrm f}(\ell,j)\mid\mathcal F_\ell)
 &\le\sum_{k=i+1}^{n}\Prob(\mathcal E_k^{\mathrm{stage}}\mid\mathcal F_\ell)\\
 &\le C_d\left(\frac{W}{R}\right)^{d-1}
 \sum_{k=i+1}^{n}\mathbf 1_{\{t\text{ lies in stage }k\}}
 \le C_d\left(\frac{W}{R}\right)^{d-1},\\
 \Prob(\mathcal E_{\mathrm c}(\ell,j)\mid\mathcal F_\ell)
 &\le\Prob(\mathcal E_i^{\mathrm{conn}}\mid\mathcal F_\ell)\\
 &\le C_d\left[
 \left(\frac{W}{R}\right)^{d-1}
 +\frac{w(X)}{R}\left(\frac{w(X)}{D^b}\right)^{d-2}\right].
 \end{aligned}
\]
Both bounds apply to the joint events in~\eqref{rb:candidate-bounds}
without conditioning on the pointer reaching $\ell$.
\end{proof}

\Needspace{10\baselineskip}
\subsection{Proof of Theorem~\ref{thm:main}}
\label{app:proof-thm-main}

\firstOrderLowerBound*

Fix $d\ge7$ and $\beta\in(0,1]$. We first show that achieving
$\|\nabla g_S(\widehat x)\|\le\delta$ with probability at least $1/2$
requires $\Omega(S)$ queries. By Lemma~\ref{lem:rb-progress}, a successful
run with few queries must skip most of the leaves. We bound the
probability of skipping a fixed leaf and then rescale $g_S$ to the
prescribed accuracy.

\Needspace{10\baselineskip}
Fix a randomized algorithm making at most $q$ queries to $g_S$ and
returning $\widehat x$. Probabilities and expectations are over the
instance and the independent random seed. A single scan can skip many
leaves. We therefore fix a leaf and count the pointer positions from
which a scan can skip it.\par\nopagebreak[4]
\begin{fact}[Skipping a fixed leaf]\label{fact:rb-skip-leaf}
For every leaf $\ell_*$,
\[
 \Prob(\ell_*\text{ is skipped})\le 2CS_0^{-\eta},
\]
where $C$ depends only on $d$ and $\beta$.
\end{fact}

\begin{proof}[Proof of Fact~\ref{fact:rb-skip-leaf}]
As in Appendix~\ref{app:proof-rb-scales}, let $X_r$ be the common duration
at level $r$ and $h$ the level of the leaves. Fix an ancestor $j$ of
$\ell_*$ of duration $X$, and let $k$ be the child of $j$ containing
$\ell_*$. For $v\in\{j,k\}$, let $\mathcal L(v)$
be the set of leaves of $v$ with index at most $\ell_*$. Since each
leaf has duration $X_h\ge1$,
\[
 |\mathcal L(j)|\le\frac{X}{X_h}\le X,\qquad
 |\mathcal L(k)|\le\frac{D}{X_h}\le D.
\]
Suppose a scan stops at $j$ and skips $\ell_*$. By
Definition~\ref{def:rb-progress}, the scan starts at a leaf
$\ell\in\mathcal L(j)$. Under rule~2 it skips only to the end of
the child containing $\ell$, so $\ell$ must also belong to
$\mathcal L(k)$. Thus
\[
 \{\ell_*\text{ is skipped at }j\}
 \subseteq
 \bigcup_{\ell\in\mathcal L(j)}\mathcal E_{\mathrm f}(\ell,j)
 \ \cup\
 \bigcup_{\ell\in\mathcal L(k)}\mathcal E_{\mathrm c}(\ell,j).
\]
Taking expectations in~\eqref{rb:candidate-stage} and~\eqref{rb:candidate-conn}
of Lemma~\ref{lem:rb-candidate} for each $\ell$ and applying the union
bound gives
\begin{equation}\label{rb:skip}
 \begin{aligned}
 \Prob(\ell_*\text{ is skipped at }j)
 &\le \sum_{\ell\in\mathcal L(j)}\Prob(\mathcal E_{\mathrm f}(\ell,j))
      +\sum_{\ell\in\mathcal L(k)}\Prob(\mathcal E_{\mathrm c}(\ell,j))\\
 &\le C_d\left[(X+D)\left(\frac{W}{R}\right)^{d-1}
      +D\frac{w(X)}{R}\left(\frac{w(X)}{D^b}\right)^{d-2}\right]
 \le C X^{-\eta},
 \end{aligned}
\end{equation}
where the last inequality follows from $D\le X$ and~\eqref{rb:margins}
of Lemma~\ref{lem:rb-scales}. The leaf $\ell_*$ has one ancestor at
each level $r<h$. Summing~\eqref{rb:skip} over these ancestors and
using Fact~\ref{fact:rb-leaf-count} gives
\[
 \Prob(\ell_*\text{ is skipped})\le C\sum_{r<h}X_r^{-\eta}
 \le 2CS_0^{-\eta}.\qedhere
\]
\end{proof}

\Needspace{10\baselineskip}
Since $C$ is independent of $S_0$, fix $S_0$ large enough that
$2CS_0^{-\eta}\le\frac14$. By Fact~\ref{fact:rb-skip-leaf}, at most
$N/4$ leaves are skipped in expectation. We now compare this with
the progress required for success.\par\nopagebreak[4]
\begin{fact}[Success probability]\label{fact:rb-success}
Let $c=\frac{1}{32S_0^{1/(b+\eta)}}$. If $S\ge 1/c$ and $q\le cS$, then
\[
 \Prob\bigl(\|\nabla g_S(\widehat x)\|\le\delta\bigr)\le\frac38.
\]
\end{fact}

\begin{proof}[Proof of Fact~\ref{fact:rb-success}]
Success requires $M=N$ by Lemma~\ref{lem:rb-progress}.
By Definition~\ref{def:rb-progress}, each of the at most $q+1$ scans,
including the output, counts at most one unskipped leaf. Hence
\[
 N\mathbf{1}_{\{\|\nabla g_S(\widehat x)\|\le\delta\}}
 \le M\le q+1+\sum_{\ell=1}^N\mathbf{1}_{\{\ell\text{ is skipped}\}}.
\]
Taking expectations and using Fact~\ref{fact:rb-skip-leaf} gives
\begin{equation}\label{rb:success}
 \Prob\bigl(\|\nabla g_S(\widehat x)\|\le\delta\bigr)
 \le\frac{\E M}{N}
 \le\frac{q+1}{N}+\frac{1}{N}\sum_{\ell=1}^N\Prob(\ell\text{ is skipped})
 \le\frac{q+1}{N}+\frac14.
\end{equation}
Since $1\le cS$ and $q\le cS$, Fact~\ref{fact:rb-leaf-count} gives
\[
 \frac{q+1}{N}\le\frac{2cS}{N}\le4cS_0^{\frac{1}{b+\eta}}=\frac18.
\]
Substituting into~\eqref{rb:success} proves the claim.
\end{proof}

\Needspace{13\baselineskip}
To apply Fact~\ref{fact:rb-success} at accuracy $\varepsilon$, recall that
$\alpha=\min\{\frac{d-1}{3},\frac{1+\beta}{\beta}\}$ and $w(S)=S^{1-1/\alpha}$.
With $C_*$ from Lemma~\ref{lem:rb-regularity}, fix
$0<c_0\le\min\{\frac13,\frac{1}{C_*}\}$. For
$0<\varepsilon\le c_0\delta\,c^{1/\alpha}$, set
\begin{equation}\label{rb:hard-family}
 S=\left(\frac{c_0\delta}{\varepsilon}\right)^\alpha,
 \qquad f(x)=\frac{c_0}{S}\,g_S\bigl(w(S)x\bigr).
\end{equation}
Then $S\ge1/c\ge S_0$.\par\nopagebreak[4]
\begin{fact}[Rescaling]\label{fact:rb-rescaling}
Every realization of $f$ belongs to $\mathcal F_{d,\beta}(1,1)$.
For every $x\in\R^d$,
\[
 \mathcal O_f(x)=\left(\frac{c_0}{S}g_S(w(S)x),
       \frac{\varepsilon}{\delta}\nabla g_S(w(S)x)\right).
\]
\end{fact}

\begin{proof}[Proof of Fact~\ref{fact:rb-rescaling}]
By Lemma~\ref{lem:rb-regularity} and~\eqref{rb:hard-family},
\[
 \begin{aligned}
 f(0)-\inf f&=\frac{c_0}{S}\bigl(g_S(0)-\inf g_S\bigr)\le3c_0\le1,\\
 {[\nabla f]_\beta}
 &=\frac{c_0w(S)^{1+\beta}}{S}[\nabla g_S]_\beta
 \le\frac{c_0w(S)^{1+\beta}}{S}\cdot C_*\frac{S}{w(S)^{1+\beta}}
 =c_0 C_*\le1.
 \end{aligned}
\]
The oracle identity follows from the chain rule and
$\frac{c_0w(S)}{S}=c_0 S^{-1/\alpha}=\frac{\varepsilon}{\delta}$.
\end{proof}

\Needspace{9\baselineskip}
\begin{proof}[Proof of Theorem~\ref{thm:main}]
Consider any randomized algorithm making at most $cS$ queries to $f$
and returning $\widehat y$. By Fact~\ref{fact:rb-rescaling}, each query
at $x$ can be simulated by one query to $g_S$ at $w(S)x$. The simulation
returns $w(S)\widehat y$, so Fact~\ref{fact:rb-success} gives
\[
 \Prob(\|\nabla f(\widehat y)\|<\varepsilon)
 =\Prob(\|\nabla g_S(w(S)\widehat y)\|<\delta)
 \le\frac38<\frac12.
\]
Since the seed is independent of the instance, the left-hand side is
the average over $f$ of the success probability over the seed. On some
fixed realization of $f$, the algorithm therefore succeeds with
probability less than $1/2$. By~\eqref{rb:hard-family},
\[
 \mathcal C_{d,\beta}(\varepsilon,1,1)>cS
 =c(c_0\delta)^\alpha\varepsilon^{-\alpha}
 \qquad\text{for }0<\varepsilon\le c_0\delta\,c^{1/\alpha}.
\]

It remains to choose the constants uniformly in $d$. Set
$d_*=\lceil4+\frac{3}{\beta}\rceil\ge7$. For $d>d_*$, extend any
$f\in\mathcal F_{d_*,\beta}(1,1)$ to $\R^{d_*}\times\R^{d-d_*}$ by
$\widetilde f(x,y)=f(x)$. Then
\[
 \widetilde f(0)-\inf\widetilde f=f(0)-\inf f,\qquad
 [\nabla\widetilde f]_\beta=[\nabla f]_\beta,\qquad
 \nabla\widetilde f(x,y)=(\nabla f(x),0).
\]
Projecting queries and outputs onto the first $d_*$ coordinates and
padding gradients with zeros preserves the query count and success
probability. Thus
\[
 \mathcal C_{d,\beta}(\varepsilon,1,1)
 \ge\mathcal C_{d_*,\beta}(\varepsilon,1,1),\qquad
 \frac{d-1}{3}\ge\frac{d_*-1}{3}\ge1+\frac{1}{\beta}.
\]
Since $\alpha=1+1/\beta$ for all $d\ge d_*$, the bound for $d_*$
holds in every larger dimension with the same constants. Taking the
minima of the lower bound constants and accuracy thresholds over
$7\le d\le d_*$ gives $c_\beta,\varepsilon_\beta>0$ as claimed.
\end{proof}

\end{document}